\documentclass[aps,prl,reprint,superscriptaddress]{revtex4-2}

\usepackage{amsmath}
\usepackage{amssymb}
\usepackage{dsfont}
\usepackage{bm}
\usepackage{graphicx}
\usepackage{mathtools}
\usepackage{hyperref}

\hypersetup{
    colorlinks=true,
    citecolor=blue,
    linkcolor=blue,
    urlcolor=blue
}
\newcommand{\id}{\mathds{1}}
\newcommand{\tr}{\operatorname{Tr}}
\newcommand{\Fsep}{F_{\mathrm{sep}}}
\newcommand{\Fmem}{F_{\mathrm{mem}}}

\begin{document}

\title{Universal Dephasing Crossover in Qubit Detector Calibration}

\author{Tariq Aziz}
\email{tariq@ahu.edu.cn}
\affiliation{State Key Laboratory of Opto-Electronic Information
Acquisition and Protection Technology, School of Physics,
Anhui University, Hefei 230601, People's Republic of China}
\affiliation{Department of Physics, Mirpur University of Science and Technology (MUST), Mirpur 10250, AJK, Pakistan}

\author{Augusto Smerzi}
\email{augustosmerzi@sztu.edu.cn}
\affiliation{College of Engineering Physics,
Shenzhen Technology University, Shenzhen 518118, China}

\author{Dong Wang}
\email{dwang@ahu.edu.cn}
\affiliation{State Key Laboratory of Opto-Electronic Information
Acquisition and Protection Technology, School of Physics,
Anhui University, Hefei 230601, People's Republic of China}

\date{\today}

\begin{abstract}
Quantum memory offers a means of improving detector
calibration, yet how this advantage develops as detector
noise decreases and the number of uses increases remains unresolved. By separating rotations of the detector
effects from other parameter variations, we show that the
optimal calibration enhancement among full-rank qubit
detectors at high contrast is determined by phase estimation
under independent dephasing. This correspondence establishes
a universal crossover from coherent accumulation, with
enhancement proportional to the number of uses, to a
noise-limited regime with enhancement approaching one
quarter of the detector contrast ratio. A simple rotating binary detector realizes this crossover.
Adaptive control gains a lasting advantage over every parallel
strategy including entangled ones when the number of uses stays
near a third of the contrast ratio instead of growing at fixed noise. Our finding sets universal precision limits for full-rank
qubit detectors of any design, and the adaptive advantage,
intrinsic to phase estimation, extends beyond calibration.
\end{abstract}

\maketitle

\textit{Introduction}---Detector imperfections
limit estimation precision~\cite{Altorio2016,Len2022,
ZhouMichalakisGefen2023} and, if uncharacterized, can bias
the reconstruction of quantum states and processes. Quantum detector tomography
reconstructs the positive-operator-valued measure (POVM)
of a device from calibrated probe states~\cite{Luis1999,
Fiurasek2001,Lundeen2009,Feito2009,Bisio2009}, with
demonstrations for optical, atomic, and superconducting-qubit
detectors~\cite{Zhang2012,Hetzel2023,Allemand2024,Chen2019}.
Recent work addresses reconstruction errors, probe
optimization, and scalable tomography~\cite{Wang2021,
Barbera2025,Xiao2023,Cattaneo2023,Zambrano2026,
AntenehPfister2026,Xiao2025}.

Ancilla-assisted detector calibration~\cite{DAriano2004}
has been demonstrated for a photon-number-resolving
detector~\cite{Brida2012}. Related methods address
measurement identification, channel estimation, and
process tomography~\cite{Ji2006,Fujiwara2001,
FujiwaraImai2008,Hotta2005,Altepeter2003}. Within quantum
estimation theory~\cite{Helstrom1969,BraunsteinCaves1994},
Das \textit{et al.} introduced the detector quantum Fisher
information (DQFI) and identified a full-rank binary qubit
detector whose multicopy spectral DQFI grows quadratically
with the number of copies~\cite{Das2026}. Single-use
precision limits, including the absence of a single-use
memory advantage for binary detectors, are established
in the first paper of this
series~\cite{AzizDetectorCalibration2026}.
For a fixed full-rank detector with a classical output,
channel-estimation bounds restrict the accessible Fisher
information to linear growth in the number of uses, even
under adaptive strategies~\cite{KatariyaWilde2021,
ZhouJiang2021,DCS2017}. For high-contrast detectors,
however, this linear regime may set in only once the
number of uses is comparable to the contrast, defined below.
Whether the precision limits of noisy phase
estimation~\cite{Huelga1997,UlamOrgikh2001,Escher2011,
DemkowiczDobrzanski2012,Kolodynski2013,
DemkowiczDobrzanskiMaccone2014,Knysh2011,Knysh2014}
and adaptive estimation~\cite{Liu2023,Kurdzialek2023,
Chiribella2008,Kurdzialek2025,KurdzialekAlbarelli2025,
Ghosh2026} determine the optimal precision of repeated
detector calibration when the number of uses and the
contrast grow together remains open.

\begin{figure}[t]
\centering
\includegraphics[width=\columnwidth]{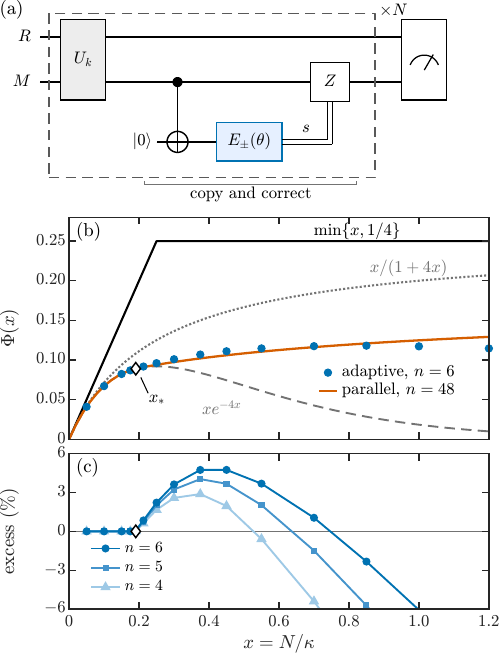}
\caption{
(a) One use of the detector-based adaptive protocol.
A control $U_k$ acts on the retained systems $R$ and $M$,
a controlled-NOT gate couples $M$ to a fresh probe $P$ in
$|0\rangle_P$, and the binary detector $E_\pm(\theta)$
measures $P$. Outcome $s=-$ controls a $Z$ correction
on $M$. A joint measurement of $M$ and $R$ follows
the last of $N$ uses.
(b) Crossover bounds, with $x=N/\kappa$ in the joint
limit $N,\kappa\to\infty$: upper bound $\min\{x,1/4\}$ (solid black),
Greenberger--Horne--Zeilinger (GHZ) lower bound
$xe^{-4x}$ (dashed gray), and channel-extension bound
$x/(1+4x)$ on $\Phi^{\rm par}(x)$ (dotted gray).
Blue circles and the orange curve show numerical
evaluations of $xf_6^{\rm ad}(2x)$ and
$xf_{48}^{\rm par}(2x)$, respectively, whose exact values
lower-bound the corresponding limiting functions~\cite{SM}.
The diamond marks $x_*=2\ln(11/10)$, where GHZ probes
attain the parallel optimum for every number of uses
and an exact four-use adaptive protocol exceeds this
value.
(c) Relative difference
$f_n^{\rm ad}(2x)/f_{48}^{\rm par}(2x)-1$
for $n=4,5,6$. Negative values compare unequal numbers
of uses and do not imply $\Phi<\Phi^{\rm par}$.
The shaded curve is the rigorous lower bound on
$f_6^{\rm ad}(2x)/f^{\rm par}(2x)-1$ from the End Matter,
which exceeds $2\%$ for $0.30\leq x\leq0.40$.
}
\label{fig:main}
\end{figure}

In this Letter, we prove that adaptive phase estimation
under independent dephasing asymptotically determines the
maximal Fisher-information enhancement of full-rank qubit
detectors, uniformly in the number of uses and with an
error bound independent of the number of outcomes, effect
geometry, and parameter derivatives. Rotating binary and
regular planar polygonal detectors attain the resulting
crossover function (Fig.~\ref{fig:main}).
At fixed contrast, an exact bound holds for
binary detectors at every number of uses: collective
strategies suppress only the projection noise of the
probe, and correlated parallel probes attain the bound
asymptotically.
We establish necessary and sufficient conditions for
enhancement proportional to detector contrast and prove
that the asymptotic equivalence of adaptive and parallel
phase estimation is not uniform as dephasing per use
vanishes. Consequently, in the joint limit, adaptive
detector calibration outperforms every parallel strategy
by more than $2\%$ over an explicit interval of the ratio
of detector uses to contrast.

\textit{Detector model and precision}---Consider a
qubit detector described by $m\geq2$ full-rank effects
$E_j(\theta)\succ0$, differentiable with respect to
a real parameter $\theta$. At the operating point
$\theta_0$, write each effect in Bloch form as
$E_j=w_j(\id+\mathbf t_j\cdot\bm\sigma)$,
where $w_j>0$, $|\mathbf t_j|<1$, and
$\bm\sigma=(X,Y,Z)$ denotes the Pauli matrices. The
derivative $D_j=\left.\partial_\theta E_j(\theta)
\right|_{\theta_0}$ has the form
$D_j=w_j(a_j\id+\mathbf b_j\cdot\bm\sigma)$,
with $a_j\in\mathbb R$ and $\mathbf b_j\in\mathbb R^3$.
POVM completeness and its derivative give
$\sum_jw_j=1$, $\sum_jw_j\mathbf t_j=0$,
$\sum_jw_ja_j=0$, and $\sum_jw_j\mathbf b_j=0$.

The eigenvalues of $E_j$ are $w_j(1\pm|\mathbf t_j|)$.
We define the detector contrast ratio, or contrast, as the
largest condition number of its effects,
$\kappa_E=\max_j[(1+|\mathbf t_j|)/(1-|\mathbf t_j|)]$.
The constraint $\kappa_E\leq\kappa$, with $\kappa\geq1$,
is equivalent to $|\mathbf t_j|\leq r_\kappa$, where
$r_\kappa=(\kappa-1)/(\kappa+1)$. For a binary readout
with symmetric assignment error $0<\varepsilon\leq1/2$,
the contrast is $\kappa_E=(1-\varepsilon)/\varepsilon$
and the visibility is $r_{\kappa_E}=1-2\varepsilon$.

For a pure probe with Bloch vector $\mathbf u$, the
classical Fisher information is
$F_C(\mathbf u)=\sum_{j=1}^{m}
[w_j(a_j+\mathbf b_j\cdot\mathbf u)^2/
(1+\mathbf t_j\cdot\mathbf u)]$.
The optimal separable-probe Fisher information is
$F_{\rm sep}=\max_{|\mathbf u|=1}F_C(\mathbf u)$.
A probe is separable if it is not entangled with
another probe or a memory. Pure probes suffice because
the Fisher information is convex in the probe state.

For $N$ uses, let $F_N^{\rm opt}(E,D)$ denote the
supremum of the local classical Fisher information at
$\theta_0$ of the joint distribution of all detector
outcomes and the final measurement outcome, over
strategies with entangled inputs, retained quantum
memories, parameter-independent controls conditioned
on previous outcomes, and a final collective
measurement~\cite{Chiribella2008,Kurdzialek2025}.
Controls and measurements may depend on the nominal
value $\theta_0$. The detector is memoryless, with
classical output and inaccessible postmeasurement
probe and environment. For separable probes with only
classical information retained between uses, the
Fisher-information chain rule gives the attainable
bound $NF_{\rm sep}$.

We define the maximal Fisher-information enhancement
over this separable benchmark as
\begin{equation}
\mathcal A_N(\kappa)=
\sup_{\substack{
m\geq2,\ \{E_j,D_j\}_{j=1}^{m}\\
E_j\succ0,\ D_j=D_j^\dagger\\
\sum_jE_j=\id,\ \sum_jD_j=0\\
\kappa_E\leq\kappa,\ F_{\rm sep}>0}}
\frac{F_N^{\rm opt}(E,D)}{NF_{\rm sep}}.
\label{eq:AN}
\end{equation}
The detector in this supremum may depend on both
$N$ and $\kappa$. Restricting $F_N^{\rm opt}$ to parallel
strategies, which apply all $N$ detector uses to a joint
input without intermediate controls, defines
$\mathcal A_N^{\rm par}(\kappa)$.

\textit{Universal dephasing crossover}---We compare
detector calibration with phase estimation under
independent dephasing~\cite{Huelga1997,
DemkowiczDobrzanski2012,Kolodynski2013}.
With $U_\theta=e^{-i\theta Z/2}$ and
$\Delta_r(\rho)=[(1+r)\rho+(1-r)Z\rho Z]/2$,
define the phase channel
\begin{equation}
\Lambda_{\theta,r}(\rho)
=\Delta_r(U_\theta^\dagger\rho U_\theta).
\label{eq:channel}
\end{equation}
The dephasing factor $0<r<1$ multiplies the
off-diagonal matrix elements in the $Z$ basis.

Let $\mathcal F_n^{\rm par}(r)$ and
$\mathcal F_n^{\rm ad}(r)$ denote the optimal quantum
Fisher information (QFI) for $n$ channel uses, allowing
arbitrary ancillas and, respectively, parallel inputs
or sequential adaptive controls~\cite{
DemkowiczDobrzanskiMaccone2014,ZhouJiang2021,
Kurdzialek2023,Kurdzialek2025}.
Both quantities are evaluated at $\theta=0$ for the
common phase $\theta$ applied at each use. Dividing
by $n^2$ gives the QFI for the total phase $t=n\theta$.

For total dephasing exponent $y=-n\ln r>0$,
define the normalized QFI
$f_n^S(y)=\mathcal F_n^S(e^{-y/n})/n^2$, where $S\in\{\mathrm{par},\mathrm{ad}\}$ labels
parallel and adaptive strategies.
Grouping consecutive channel uses into blocks
establishes
\begin{equation}
f^S(y)=
\lim_{n\to\infty}f_n^S(y)
=\sup_{n\geq1}f_n^S(y)
\label{eq:fS}
\end{equation}
and the continuity of $f^S(y)$~\cite{SM}. An analogous
scaling function is known for parallel interferometry with
photon loss~\cite{Knysh2011}.
Since phase rotation and dephasing commute,
$T^2f^{\rm ad}(y)$ also gives the optimal frequency
QFI of a probe qubit with noiseless ancillas,
interrogation time $T$, and transverse coherence
decay rate $y/T$, in the limit of instantaneous
controls separated by vanishing time
intervals~\cite{DCS2017,Sekatski2017}.
We define the crossover functions
$\Phi^S(x)=xf^S(2x)$ and write $\Phi=\Phi^{\rm ad}$.

\textit{Theorem}---For all $\kappa>1$ and $N\geq1$,
\begin{equation}
0\leq
\sqrt{\frac{\mathcal A_N(\kappa)}{\kappa}}
-
\sqrt{\frac{\mathcal F_N^{\rm ad}(r_\kappa)}{N\kappa}}
\leq\delta_\kappa.
\label{eq:uniform}
\end{equation}
The explicit bound $\delta_\kappa$ of Ref.~\cite{SM}
depends only on $\kappa$ and satisfies
$\delta_\kappa\sqrt{\ln\kappa}\to1$. This logarithmic rate
is optimal: at $N=1$, the difference is asymptotic to
$1/\sqrt{2\ln\kappa}$,
since $\mathcal A_1(\kappa)\sim\kappa/(2\ln\kappa)$~\cite{AzizDetectorCalibration2026}
and $\mathcal F_1^{\rm ad}(r_\kappa)\leq1$.

For every $x>0$, along any sequence satisfying
$N,\kappa\to\infty$ and $N/\kappa\to x$, so that the total
dephasing exponent $-N\ln r_\kappa\to2x$,
\begin{equation}
\lim
\frac{\mathcal A_N(\kappa)}{\kappa}
=
\Phi(x)=xf^{\rm ad}(2x).
\label{eq:main}
\end{equation}
Moreover, the convergence is uniform in $N$
\begin{equation}
\lim_{\kappa\to\infty}
\sup_{N\geq1}
\left|
\frac{\mathcal A_N(\kappa)}{\kappa}
-\Phi\left(\frac{N}{\kappa}\right)
\right|=0.
\label{eq:uniform_absolute_main}
\end{equation}
The continuous function $\Phi$ satisfies
$xe^{-4x}\leq\Phi(x)\leq\min\{x,1/4\}$, with
$\Phi(x)/x\to1$ as $x\downarrow0$ and
$\Phi(x)\to1/4$ as $x\to\infty$.
The same joint limit holds when the supremum in
Eq.~\eqref{eq:AN} is restricted to any fixed number of
outcomes $m\geq2$. Regular planar polygonal detectors
attain this limit as shown below.

\textit{Two outcomes suffice in the joint limit}---Consider the rotating
binary detector
\begin{equation}
E_\pm(\theta)=
\frac12\left[
\id\pm r_\kappa
(\cos\theta\,X+\sin\theta\,Y)
\right].
\label{eq:binary}
\end{equation}
Its effects are full rank and have contrast $\kappa$.
At $\theta_0=0$, a pure probe with Bloch vector
$\mathbf u$ gives Fisher information
$F_C(\mathbf u)=r_\kappa^2u_y^2/(1-r_\kappa^2u_x^2)$.
The maximum is $F_{\rm sep}=r_\kappa^2$, attained at
$\mathbf u=\pm\hat{\mathbf y}$.
Writing $E_\pm(\theta)=
U_\theta\Delta_{r_\kappa}(P_\pm)U_\theta^\dagger$,
where $P_\pm=(\id\pm X)/2$, realizes the detector
as the channel in Eq.~\eqref{eq:channel} followed
by a fixed projective measurement.

Conversely, the detector simulates this channel on a
retained memory qubit $M$. A controlled-NOT gate from $M$
to a fresh probe $P$ in $|0\rangle_P$ is followed by
detector measurement of $P$ and, for outcome $-$, a $Z$
correction on $M$ [Fig.~\ref{fig:main}(a)]. Both outcomes
have probability $1/2$, independently of $\theta$ and
the memory state. The corrected memory state is
$\Lambda_{\theta,r_\kappa}(\rho_M)$, also when $M$ is
entangled with other retained systems. The two simulations
give $F_N^{\rm opt}(E,D)=\mathcal F_N^{\rm ad}(r_\kappa)$
for every $N$, implying
$\mathcal A_N(\kappa)\geq
\mathcal F_N^{\rm ad}(r_\kappa)/(Nr_\kappa^2)$.
They also preserve parallel strategies, with a separate
probe for each channel input and all outcome-dependent
corrections incorporated into the final collective
measurement.

Regular planar polygonal detectors have effects
$E_j(\theta)=m^{-1}\{\id+r_\kappa[\cos(\theta+\phi_j)X
+\sin(\theta+\phi_j)Y]\}$, with $\phi_j=2\pi j/m$ and
$j=1,\ldots,m$. The same channel equivalence gives
$F_N^{\rm opt}=\mathcal F_N^{\rm ad}(r_\kappa)$, and
$F_{\rm sep}=1-2\sqrt\kappa\,(1-r_{\sqrt\kappa}^m)
/[(\kappa+1)(1+r_{\sqrt\kappa}^m)]$~\cite{SM}.
Increasing $m$ lowers $F_{\rm sep}$ but not $F_N^{\rm opt}$.
These detectors attain the same joint limit $\Phi$.

A single retained memory qubit gives an explicit lower
bound without intermediate adaptive controls. Starting
from $|+\rangle=(|0\rangle+|1\rangle)/\sqrt2$, the corrected
memory coherence after $N$ applications is
$r_\kappa^Ne^{iN\theta}/2$. A final $Y$ measurement
at $\theta_0=0$ attains the QFI $N^2r_\kappa^{2N}$,
giving $\mathcal A_N(\kappa)\geq Nr_\kappa^{2N-2}$.
The $Z$ corrections commute with subsequent
controlled-NOT gates and phase channels and can be
implemented by relabeling the final measurement outcomes
according to the parity of negative detector outcomes.
Real-time feed-forward is unnecessary.

\textit{Proof of the upper bound}---We prove the upper
bound in Eq.~\eqref{eq:uniform}. Rescaling the derivatives
by $F_{\rm sep}^{-1/2}$ sets $F_{\rm sep}=1$.
The proof separates the detector derivative into a
common rotation of the effects and a residual derivative
whose Fisher-information contribution is bounded
through a purification of the repeated-use protocol.

\textit{(i) A common probe distribution.}
Define $\mathbf g=\sum_jw_j\mathbf t_j\times\mathbf b_j$
and the matrix
\begin{equation}
Q=\sum_jw_j\left[
\mathbf t_j\mathbf t_j^T+
(1-|\mathbf t_j|^2)\id_3
\right],
\label{eq:gQ}
\end{equation}
where $\id_3$ is the three-dimensional identity.
The matrix satisfies $0\prec Q\preceq\id_3$.
For any unit vector $\mathbf e$, set
$s_j=|\mathbf e\times\mathbf t_j|$,
$h_j=\sqrt{1-s_j^2}$, and
$\mathbf u_j=(\mathbf e\times\mathbf t_j)/s_j$.
For $s_j=0$, choose any unit vector $\mathbf u_j$
orthogonal to $\mathbf e$.

Averaging $F_C(\mathbf u)$ over pure probes on the
great circle orthogonal to $\mathbf e$ gives
$\sum_jw_j(\mathbf b_j\cdot\mathbf u_j)^2/(1+h_j)
\leq1$, using the integral
$(2\pi)^{-1}\int_0^{2\pi}
\sin^2\varphi/(1+s_j\cos\varphi)\,d\varphi
=1/(1+h_j)$.
The Cauchy--Schwarz inequality gives
\begin{equation}
|\mathbf e\cdot\mathbf g|^2
\leq
\sum_jw_js_j^2(1+h_j)
\leq1+\sqrt{\mathbf e^TQ\mathbf e}.
\label{eq:circle}
\end{equation}
This estimate uses the same probe distribution for
all detector outcomes.

Set $d_\kappa=(1+\ln\kappa)/\kappa$ and
$\mathsf P_\kappa=\mathds{1}_{[0,d_\kappa]}(Q)$,
the spectral projector onto eigenvalues of $Q$
not exceeding $d_\kappa$. Decompose
$\mathbf g=\bm\omega+Q\mathbf v$, where
$\bm\omega=\mathsf P_\kappa\mathbf g$ and
$\mathbf v=Q^{-1}(\id_3-\mathsf P_\kappa)\mathbf g$.
Equation~\eqref{eq:circle} gives
\begin{equation}
|\bm\omega|^2\leq1+\sqrt{d_\kappa},
\qquad
\mathbf v^TQ\mathbf v\leq\frac{2}{d_\kappa}.
\label{eq:split}
\end{equation}

\textit{(ii) Isometric representation of detector
derivatives.}
We use the purification representation of channel
estimation~\cite{FujiwaraImai2008,Escher2011,
DemkowiczDobrzanski2012,DCS2017,Kurdzialek2023}.
Let $L_j$ be the symmetric logarithmic derivative
defined by $\{E_j,L_j\}=2D_j$. Set $V_j=E_j^{1/2}$
and define the isometry
$V=\sum_j|j\rangle_{\rm out}|j\rangle_{\rm env}
\otimes V_j$.
For an operator column $X$ with components $X_j$,
write $V^\dagger X=\sum_jV_j^\dagger X_j$ and
$\|X\|^2=\|\sum_jX_j^\dagger X_j\|_\infty$,
where $\|\cdot\|_\infty$ denotes the operator norm.
The column $X$ represents detector derivatives
$G_j$ if $V_j^\dagger X_j+X_j^\dagger V_j=G_j$.

The columns $W_j=V_jL_j/2$ and
$R_j=iV_j(\bm\omega\cdot\bm\sigma)/2$
represent $D_j$ and the common-rotation derivative
$D_j^{\rm rot}
=w_j(\bm\omega\times\mathbf t_j)\cdot\bm\sigma$,
respectively. Define
\begin{equation}
C_j=\frac{i}{2}\left[
(\mathbf t_j\cdot\mathbf v)V_j+
w_j(1-|\mathbf t_j|^2)
E_j^{-1/2}(\mathbf v\cdot\bm\sigma)
\right].
\label{eq:Cj}
\end{equation}
The operator $V_j^\dagger C_j$ is anti-Hermitian,
and $C$ represents the zero derivative. Summation
over $j$ gives
$V^\dagger C=i(Q\mathbf v)\cdot\bm\sigma/2$,
$V^\dagger W=i\mathbf g\cdot\bm\sigma/2$, and
$V^\dagger R=i\bm\omega\cdot\bm\sigma/2$.
The column $B=W-R-C$ represents the residual
derivative $D-D^{\rm rot}$ and satisfies
\begin{equation}
V^\dagger B=0,\qquad
\|B\|\leq
\sqrt{\frac{3\kappa}{1+\ln\kappa}}
+\frac{|\bm\omega|}{2}
+\sqrt{\frac{2}{d_\kappa}}.
\label{eq:B}
\end{equation}
A maximally entangled probe--memory input gives
$F_{\rm Bell}=\frac12\sum_j\tr(E_jL_j^2)$, and comparison
with the Haar-averaged probe Fisher information gives
$F_{\rm Bell}\leq6\kappa F_{\rm sep}/(1+\ln\kappa)$~\cite{SM}.
Equation~\eqref{eq:B} then follows from
$\|W\|^2\leq\frac14\sum_j\tr(L_jE_jL_j)=F_{\rm Bell}/2$,
$\|R\|=|\bm\omega|/2$, and
$\|C\|^2\leq\mathbf v^TQ\mathbf v$.

Since $V^\dagger B=0$, the isometry family
$V_h=(V+hB)(\id+h^2B^\dagger B)^{-1/2}$ realizes the
residual derivative at $h=0$. In a purification of an
arbitrary $N$-use strategy, the derivative of the final
state is a sum of $N$ vectors, each with $V$ replaced by
$B$ at a single use. Contracting subsequent isometries
gives $V^\dagger B=0$ in the inner product of any two
distinct derivative vectors. Their orthogonality
bounds the pure-state QFI by $4N\|B\|^2$, including
for controls conditioned on previous outcomes.

At the common operating point, the square root of
the classical Fisher information is the Euclidean
norm of the probability derivatives weighted by the
inverse square roots of their positive base
probabilities. Outcomes of zero base probability
have zero first derivative. The triangle inequality
and optimization over strategies give
\begin{equation}
\left|
\sqrt{F_N^{\rm opt}(D)}
-
\sqrt{F_N^{\rm opt}(D^{\rm rot})}
\right|
\leq2\sqrt N\,\|B\|.
\label{eq:orth}
\end{equation}
Here the effects $\{E_j\}$ are fixed in both
optimizations.

\textit{(iii) Simulation by a dephasing channel.}
For $\bm\omega\ne0$, set
$\mathbf e=\bm\omega/|\bm\omega|$ and decompose
$\mathbf t_j=\mathbf t_j^\parallel+\mathbf t_j^\perp$
into components parallel and perpendicular to
$\mathbf e$. The operators
$H_j=w_j[\id+(\mathbf t_j^\parallel+
\mathbf t_j^\perp/r_\kappa)\cdot\bm\sigma]$
form a POVM since $\sum_jw_j\mathbf t_j=0$
and $|\mathbf t_j|\leq r_\kappa$.
Dephasing along $\mathbf e$ with factor $r_\kappa$
maps $H_j$ to $E_j$. For a local rotation parameter
$\tau$, a phase channel with phase $\tau|\bm\omega|$
about $\mathbf e$, followed by this fixed POVM,
realizes the detector family
$E_j(\tau)=U_\tau E_jU_\tau^\dagger$, where
$U_\tau=e^{-i\tau\bm\omega\cdot\bm\sigma/2}$.
Its derivative at $\tau=0$ is $D_j^{\rm rot}$.
Monotonicity of the QFI under parameter-independent
quantum operations~\cite{Helstrom1969,
BraunsteinCaves1994} gives
$F_N^{\rm opt}(D^{\rm rot})\leq
|\bm\omega|^2\mathcal F_N^{\rm ad}(r_\kappa)$.
The inequality also holds for $\bm\omega=0$.
Combining Eqs.~\eqref{eq:B} and \eqref{eq:orth} with
this inequality and restoring the original
Fisher-information normalization gives
\begin{equation}
\sqrt{\frac{F_N^{\rm opt}}{NF_{\rm sep}}}
\leq
|\bm\omega|\left(
1+\sqrt{\frac{\mathcal F_N^{\rm ad}(r_\kappa)}{N}}
\right)
+\frac{\sqrt{12}+2\sqrt2}{\sqrt{d_\kappa}},
\label{eq:comparison}
\end{equation}
where $\bm\omega$ is evaluated with the normalized
derivatives.

Classical simulation~\cite{DemkowiczDobrzanski2012,
DemkowiczDobrzanskiMaccone2014} with Gaussian random phases
gives $\mathcal F_N^{\rm ad}(r_\kappa)/(N\kappa)
\leq[2\kappa(-\ln r_\kappa)]^{-1}\leq1/4$.
Refined estimates for $\|W\|$ and $\|C\|$ and an optimized
spectral threshold then yield
Eq.~\eqref{eq:uniform}~\cite{SM}.
The binary construction supplies the lower bound.
Since $-N\ln r_\kappa=2N/\kappa+O(N/\kappa^3)$,
Eq.~\eqref{eq:fS} and continuity give
Eq.~\eqref{eq:main} whenever $N/\kappa\to x>0$.
Uniform convergence, Eq.~\eqref{eq:uniform_absolute_main},
follows by also treating $N/\kappa\to0$ and
$N/\kappa\to\infty$~\cite{SM}.
Equations~\eqref{eq:uniform}--\eqref{eq:uniform_absolute_main}
also hold for their parallel counterparts, since each
step above applies within the parallel class~\cite{SM}.

\textit{Detector geometry}---The same construction
provides a precision bound for an individual detector
with $F_{\rm sep}>0$. Return to the original
derivatives, without imposing $F_{\rm sep}=1$. Choosing $\bm\omega=0$ and
$\mathbf v=Q^{-1}\mathbf g$ in step (ii) gives
$V^\dagger(W-C)=0$. The orthogonality argument
bounds the Fisher information of the full detector
derivative by $4N\|W-C\|^2$. Consequently,
\begin{equation}
\begin{aligned}
\frac{F_N^{\rm opt}(E,D)}{NF_{\rm sep}}
&\leq
\left[
\sqrt{\frac{2F_{\rm Bell}}{F_{\rm sep}}}
+
2\sqrt{\frac{\mathbf g^TQ^{-1}\mathbf g}{F_{\rm sep}}}
\right]^2\\
&\leq
\left[
\sqrt{\frac{12\kappa_E}{1+\ln\kappa_E}}
+\sqrt{\frac{8}{q_{\min}}}
\right]^2,
\end{aligned}
\label{eq:single_detector}
\end{equation}
where $q_{\min}=\lambda_{\min}(Q)$ and
$\mathbf g$ is evaluated using the original derivatives.
The second inequality follows from the Bell-input
estimate and $|\mathbf g|^2\leq2F_{\rm sep}$
(End Matter).

For sequences with $\kappa_E\to\infty$, define
$G_N=F_N^{\rm opt}/(NF_{\rm sep})$. We have
$\liminf G_N/\kappa_E>0$ if and only if
$\liminf N/\kappa_E>0$ and
$\liminf\mathbf g^TQ^{-1}\mathbf g/(\kappa_EF_{\rm sep})>0$.
The latter condition is equivalent to the existence of
unit vectors $\mathbf e$ with
$\mathbf e^TQ\mathbf e=O(\kappa_E^{-1})$ and
$|\mathbf e\cdot\mathbf g|^2\geq cF_{\rm sep}$
for a fixed $c>0$. On average over the weights $w_j$, the effects must
approach rank one with Bloch vectors near the plane
orthogonal to $\mathbf e$, and the derivative must retain
a nonvanishing normalized rotational component about
$\mathbf e$.
These conditions are necessary (End Matter), and a single
memory qubit with outcome-dependent rotations about
$\mathbf e$ attains an enhancement proportional to
$\kappa_E$ whenever they hold~\cite{SM}.

For a tetrahedral detector with effects
$E_j=(\id+r\mathbf n_j\cdot\bm\sigma)/4$,
where $0<r<1$ and $\mathbf n_j$ are unit vectors
toward the tetrahedron vertices,
$Q=(1-2r^2/3)\id_3$.
Equation~\eqref{eq:single_detector} bounds its
enhancement by $O(\kappa_E/\ln\kappa_E)$, uniformly
in $N$ and the parameter derivatives.

Equation~\eqref{eq:single_detector} also bounds the
accessible Fisher information of every fixed full-rank
qubit detector linearly in $N$.

\textit{Binary detectors}---For two outcomes, the linear
rate is exact. Write $E=E_+$, $D=D_+$, and
$A=E(\id-E)$, and let $e_1\leq e_2$ be the eigenvalues
of $E$. For every $N$ and every strategy,
\begin{equation}
\begin{aligned}
\frac{F_N^{\rm opt}}{N}
&\leq\max_{\psi}
\frac{\langle D\rangle_\psi^2}{\langle A\rangle_\psi}\\
&\leq\frac{F_{\rm sep}}{\mathcal B_E^2}
\leq\frac{(\kappa_E+1)^2}{4\kappa_E}\,F_{\rm sep},
\end{aligned}
\label{eq:binary_law}
\end{equation}
where
$\mathcal B_E=\sqrt{e_1e_2}+\sqrt{(1-e_1)(1-e_2)}$
is the Bhattacharyya coefficient of the outcome
distributions of the two eigenstates of $E$ (End Matter).
Correlated parallel probes attain the first bound as
$N\to\infty$, without memory or adaptive control.
Since $\langle E\rangle_\psi(1-\langle E\rangle_\psi)
=\langle A\rangle_\psi+\mathrm{Var}_\psi E$, correlations
across uses can suppress the projection noise
$\mathrm{Var}_\psi E$ of a separable probe but not the
intrinsic detector noise $\langle A\rangle_\psi$.
If $[E,D]=0$, an eigenstate attains the first bound
without projection noise, and no strategy exceeds
$NF_{\rm sep}$. For rotating detectors with asymmetric
assignment errors, the rate reduces to that of phase
estimation with noisy readout~\cite{Len2022}.
For Eq.~\eqref{eq:binary}, all three bounds coincide
and are attained as $N\to\infty$. For the binary detector
of Example~6 in Supplemental Material~IX of
Ref.~\cite{Das2026} ($k=1$, $p=1/4$), $A=\id/8$ and
$D^2=2\id$ give $F_N^{\rm opt}\leq16N$, with equality as
$N\to\infty$. Its asymptotic enhancement, $2$, is the
maximum allowed by its contrast. Its multicopy spectral
DQFI, $4N(N+1)$, exceeds the optimal accessible Fisher
information for every $N\geq4$, even with arbitrary
adaptive controls and retained quantum memories
(End Matter).

\textit{Precision regimes}---GHZ probes and the
noiseless QFI bound give $e^{-2y}\leq f^S(y)\leq1$,
implying $\Phi(x)/x\to1$ as $x\downarrow0$.

For $\kappa/\ln\kappa\ll N\ll\kappa$, the
single-memory-qubit protocol gives
$\mathcal A_N(\kappa)/N\geq r_\kappa^{2N-2}\to1$.
Equation~\eqref{eq:comparison} gives the matching
upper bound, establishing $\mathcal A_N(\kappa)\sim N$
(Table~\ref{tab:regimes}).
Using $\mathcal A_N(\kappa)\geq\mathcal A_1(\kappa)
\sim\kappa/(2\ln\kappa)$~\cite{AzizDetectorCalibration2026}
and Eq.~\eqref{eq:comparison}, we obtain
$\mathcal A_N(\kappa)=\Theta(\max\{\kappa/\ln\kappa,
\min\{N,\kappa\}\})$ uniformly in $N\geq1$
as $\kappa\to\infty$~\cite{SM}.

For fixed $0<r<1$, the optimal asymptotic QFI per use
of both strategy classes is $r^2/(1-r^2)$, attainable
with spin-squeezed probes~\cite{UlamOrgikh2001,
Escher2011,DemkowiczDobrzanski2012,Kolodynski2013,
Knysh2014,ZhouJiang2021,Kurdzialek2023}.
Taking $n=\lceil y/a\rceil$ at fixed $a>0$ gives
$\liminf_{y\to\infty}yf^S(y)\geq a/(e^{2a}-1)$.
Taking $a\downarrow0$ and using the Gaussian
random-phase bound $f^S(y)\leq1/(2y)$ establishes
$yf^S(y)\to1/2$ and $\Phi(x)\to1/4$ as
$x\to\infty$~\cite{SM}.

The regularized enhancement
$\mathcal A_{\rm reg}(\kappa)=\sup_{N\geq1}\mathcal A_N(\kappa)$
satisfies $\mathcal A_{\rm reg}(\kappa)\sim\kappa/4$
as $\kappa\to\infty$. Taking $m,N\to\infty$ in the
polygonal family gives
$\mathcal A_{\rm reg}(\kappa)\geq(\kappa+1)
(\sqrt\kappa+1)^2/(4\kappa)$, whereas
binary detectors cannot exceed
$(\kappa+1)^2/(4\kappa)$ [Eq.~\eqref{eq:binary_law}].
At $\kappa=99$ ($1\%$ symmetric binary assignment error),
these factors are approximately $30.28$ and $25.25$,
respectively.

\begin{table}[b]
\caption{Leading optimal Fisher-information enhancements
as $\kappa\to\infty$. The single-use result follows
from Ref.~\cite{AzizDetectorCalibration2026}.}
\label{tab:regimes}
\begin{ruledtabular}
\begin{tabular}{lll}
Regime & Enhancement & Detector family\\
\hline
$N=1$
& $\kappa/(2\ln\kappa)$
& Growing $m$\\
$\kappa/\ln\kappa\ll N\ll\kappa$
& $N$
& Binary\\
$N/\kappa\to x>0$
& $\kappa\Phi(x)$
& Binary\\
Regularized
& $\kappa/4$
& Binary
\end{tabular}
\end{ruledtabular}
\end{table}

\textit{Adaptive control}---Adaptive and parallel
strategies attain different crossover functions.
For every fixed $0<r<1$, the ratio of the adaptive
and parallel phase QFIs tends to one as the number
of uses increases~\cite{ZhouJiang2021,Kurdzialek2023}.
This equivalence is not uniform as $r\to1$.
A protocol with six channel uses on a qubit and a
noiseless qutrit, with fixed unitary controls between
uses, gives (End Matter)
\begin{equation}
f_6^{\rm ad}(2x)>1.02\,f^{\rm par}(2x),
\qquad 0.30\leq x\leq0.40.
\label{eq:separation}
\end{equation}
The parallel benchmark allows any number of uses and
arbitrary ancillas. Consequently, in the joint limit,
$(\mathcal A_N-\mathcal A_N^{\rm par})/\kappa
\to\Phi(x)-\Phi^{\rm par}(x)>0.02\,\Phi^{\rm par}(x)$
on this interval. Strict separation also holds at
$x_*=2\ln(11/10)$, where GHZ probes attain the parallel
optimum for every number of uses~\cite{SM}.

The advantage persists at finite $N$. For the detector
in Eq.~\eqref{eq:binary}, the two simulations preserve
both strategy classes, and grouping the uses into six
equal blocks shows that adaptive control exceeds every
parallel strategy by more than $2\%$ whenever $6$ divides
$N$ and $-N\ln r_\kappa\in[0.60,0.80]$. At $1\%$ assignment
error, this holds for $N=30$ and $36$, with enhancements
above $10$ over separable probes.

Finite-use adaptive advantages have been reported
previously~\cite{Liu2023,Kurdzialek2023,Kurdzialek2025}.
A Gram-matrix semidefinite program gives relative
adaptive advantages of $3.93\%$ at $x=0.30$ and
$6.40\%$ at $x=0.45$ for six uses, compared with
the six-use parallel optima~\cite{SM}.
These values are numerical, whereas
Eq.~\eqref{eq:separation} is proved in exact rational
arithmetic.
The channel-extension bound gives
$\Phi^{\rm par}(x)\leq x/(1+4x)$~\cite{Kolodynski2013}.

\textit{Discussion}---A detector with a classical output
can transfer parameter information to a retained quantum
memory. The common rotation of the detector effects can
produce a contrast-proportional enhancement, whereas
the residual derivative contributes at most
$O(N\kappa/\ln\kappa)F_{\rm sep}$.
The optimal joint-limit enhancement requires neither
many outcomes nor access to the detector
environment.

Suppose that parameter-independent memory noise acts
independently after each detector application, is covariant
under rotations about $Z$, and multiplies transverse
coherence by $0\leq\eta\leq1$. The single-memory-qubit
protocol gives $F_N=N^2(r_\kappa\eta)^{2N}$.
For memory dephasing at rate $\gamma$ over an interval
$\Delta t$ per use, $\eta=e^{-\gamma\Delta t}$.
Preserving the ideal Fisher information for
$N\sim\kappa$ requires
$\gamma\Delta t\ll1/\kappa$~\cite{SM}.

Measuring and reinitializing the memory after every
$L$ detector applications gives the Fisher-information
enhancement $L(r_\kappa\eta)^{2L}/r_\kappa^2$ per
application. An optimal integer interrogation length
within this protocol family is
\begin{equation}
L_{\rm opt}=
\max\left\{
1,\left\lceil
\frac{(r_\kappa\eta)^2}{1-(r_\kappa\eta)^2}
\right\rceil
\right\}.
\label{eq:optimal_block_length}
\end{equation}
For symmetric assignment error $\varepsilon\ll1$
and $\gamma\Delta t\ll1$,
$L_{\rm opt}\sim1/(4\varepsilon+2\gamma\Delta t)$,
and the corresponding enhancement is asymptotic to
$[e(4\varepsilon+2\gamma\Delta t)]^{-1}$.
For $\varepsilon=1\%$ and
$\gamma\Delta t=5\times10^{-3}$,
$L_{\rm opt}=20$ gives an enhancement of $7.60$.
The estimates neglect preparation, gate, reset,
and final-measurement errors and reset-time overhead.

For multiparameter estimation, the trace of the Fisher
information matrix does not determine the precision along
individual parameter directions~\cite{
GillMassar2000,Aziz2026}.
The extension to complete detector tomography
requires a separate analysis of the Fisher
information matrix and the estimation criterion~\cite{
Pukelsheim2006,AzizDetectorCalibration2026}.

Our results establish a universal precision limit
for repeated qubit detector calibration and characterize
the detectors attaining enhancements proportional
to their contrast. Rotating binary detectors attain
the precision limits of adaptive phase estimation
under independent dephasing. At fixed contrast,
correlations across uses suppress only the projection
noise of binary detectors, and parallel probes suffice
asymptotically; when the contrast grows with the number
of uses, adaptive control retains a finite advantage.
Extending this correspondence to higher-dimensional
detectors, noisy controls, and repeated-use
multiparameter estimation remains open.

%=========================================================
% REFERENCES
%=========================================================

%=========================================================
% END MATTER
%=========================================================

\clearpage
\section*{End Matter}

\textit{Adaptive--parallel separation}---We prove
Eq.~\eqref{eq:separation}. Write $t$ for the total phase,
$2x$ for the total dephasing exponent, and $s=10x-3$.
The separation at $x_*$ is proved in Secs.~S7.A and S7.B
of Ref.~\cite{SM}.

\emph{Parallel bound.} For $n$ parallel uses, purify each
dephasing channel by attaching coherent environment
states $|\pm\sqrt{x/n}\rangle$, with overlap $e^{-2x/n}$,
to $|0\rangle$ and $|1\rangle$, respectively.
A computational-basis string with Hamming weight $k$
acquires the phase $e^{itz/2}$, with $z=1-2k/n$.
An orthogonal change of environment modes, independent of
the string, gives this branch the coherent amplitude
$\sqrt x\,z$ in the symmetric mode and the mean photon
number $x(1-z^2)$ in the remaining modes. Apply
$e^{-itH/2}$ to the environment, where
$H=\sum_{j=0,1}H_j\otimes\Pi_j$, $\Pi_j$ projects onto
$j$ photons in the remaining modes, and $H_j$ acts on the
symmetric mode. In its number basis,
\begin{equation*}
H_0=\sqrt x
\begin{pmatrix}
0&a&0&\sqrt6 b\\
a&0&\sqrt2 c&0\\
0&\sqrt2 c&0&\sqrt{12}d\\
\sqrt6 b&0&\sqrt{12}d&0
\end{pmatrix},
\qquad H_1=\sqrt x\,hX,
\end{equation*}
with $u=2s-1$, $10^4a=10480-1192u+162u^2-22u^3$, and
$10^4(b,c,d,h)=(555-4u,3207+182u,170+28u,3782+205u)$.
The QFI of a pure state is at most four times the second
moment of its generator~\cite{FujiwaraImai2008,Escher2011}.
Since the system strings are orthogonal, this moment is an
average of the branch values of $\langle(z-H)^2\rangle$
for any input and ancilla. Let $v_j$ have the entries
$(\sqrt x\,z)^\ell/\sqrt{\ell!}$ with $0\leq\ell<4-2j$.
The coherent-state weight $e^{-xz^2}$ and the Poisson
weights of the remaining modes give, for every $n$ and
hence for $f^{\rm par}$, with $w=z^2$,
\begin{equation}
\begin{aligned}
f^{\rm par}(2x)&\leq\max_{0\leq w\leq1}
\bigl[w+e^{-x}P(s,w)\bigr],\\
P(s,w)&=\sum_{j=0,1}[x(1-w)]^j\,
v_j^T(H_j^2-2zH_j)v_j .
\end{aligned}
\label{eq:end_parallel}
\end{equation}
Since $H_j$ couples number states of opposite parity,
$P$ is a polynomial in $s$ and $w$.

\emph{Adaptive protocol.} Apply six channel uses, each
with phase $t/6$ and coherence $r=T_5(x/3)\leq e^{-x/3}$,
where $T_k(v)=\sum_{j=0}^k(-v)^j/j!$; additional known
dephasing realizes this coherence. The register is a
qubit and a qutrit, initially in
$\rho=\operatorname{diag}(1,0,0,0,0,0)$ with $\dot\rho=0$,
where the dot denotes $\partial_t$ at $t=0$. Let
$R_{ij}(p)$ rotate the $(i,j)$ plane by
$\alpha=2\arctan(p/1000)$, with first column
$(\cos\alpha,\sin\alpha)^T$; its entries are rational.
For the successive columns $(p,q,\ell)^T$ of
\begin{equation*}
\begin{pmatrix}
0&12&207&153&601&658\\
0&-226&-390&180&-200&79\\
0&-1161&-668&654&-168&151
\end{pmatrix},
\end{equation*}
set $O=R_{12}(p)R_{13}(q)R_{23}(\ell)$ and
$J=\left(\begin{smallmatrix}0&O^T\\O&0\end{smallmatrix}\right)$.
Each $J$ is unitarily equivalent to $Z\otimes\id_3$, so
fixed basis changes implement the channel uses as
\begin{equation*}
\begin{aligned}
\rho'&=\tfrac12[(1+r)\rho+(1-r)J\rho J],\\
\dot\rho'&=\tfrac12[(1+r)\dot\rho+(1-r)J\dot\rho J]
+\tfrac{i}{12}[J,\rho'].
\end{aligned}
\end{equation*}
Finally, measure the eigenbasis of
$L=i\left(\begin{smallmatrix}0&-Y^T\\Y&0\end{smallmatrix}\right)$,
where
\begin{equation*}
10^3Y=(1-s)\!\left(
\begin{smallmatrix}
480&454&13\\
266&284&115\\
-108&-3&-289
\end{smallmatrix}\right)
+s\left(
\begin{smallmatrix}
424&422&12\\
237&266&108\\
-94&-2&-269
\end{smallmatrix}\right).
\end{equation*}
For eigenvalues $\lambda$ of $L$ with probability
$p_\lambda>0$, $\dot p_\lambda^2/p_\lambda\geq2\lambda\dot p_\lambda
-\lambda^2p_\lambda$, and those with $p_\lambda=0$
have $\dot p_\lambda=0$. Summation gives
$f_6^{\rm ad}(2x)\geq B(s)=2\tr(\dot\rho L)-\tr(\rho L^2)$.

\emph{Exact check.} Since $T_5(x)\leq e^{-x}\leq T_6(x)$
and the bracket in Eq.~\eqref{eq:end_parallel} is affine
in $e^{-x}$, it suffices that
$\mathcal C_k(s,w)=B(s)-\frac{51}{50}[w+T_k(x)P(s,w)]$ is
positive on $[0,1]^2$ for $k=5,6$. Each
$\mathcal C_k=\sum_{i,j}c^{(k)}_{ij}s^iw^j$ has degree at
most $32$ in $s$ and $3$ in $w$. Its coefficients in the
product Bernstein basis of degrees $(32,8)$,
$b^{(k)}_{mn}=\sum_{i\leq m,\,j\leq n}c^{(k)}_{ij}
\binom mi\binom nj/[\binom{32}i\binom8j]$, are all positive
in exact rational arithmetic, with minima
$2.19\times10^{-5}$ and $2.72\times10^{-5}$. The basis
functions are nonnegative and sum to one, which proves
Eq.~\eqref{eq:separation}.

\textit{Individual-detector precision bound}---We
prove Eq.~\eqref{eq:single_detector} using the original
derivative normalization. Choose $\bm\omega=0$ and
$\mathbf v=Q^{-1}\mathbf g$. The identities
$V^\dagger W=i\mathbf g\cdot\bm\sigma/2$ and
$V^\dagger C=i(Q\mathbf v)\cdot\bm\sigma/2$
give $V^\dagger B=0$ for $B=W-C$. Since $C$
represents the zero derivative, $B$ represents
the full detector derivative $D$. The orthogonality
argument of step (ii) gives
\begin{equation}
F_N^{\rm opt}\leq4N\|W-C\|^2
\leq4N(\|W\|+\|C\|)^2.
\label{eq:end_single_detector}
\end{equation}
The estimates $\|W\|^2\leq F_{\rm Bell}/2$ and
$\|C\|^2\leq\mathbf g^TQ^{-1}\mathbf g$ give
the first inequality in Eq.~\eqref{eq:single_detector}.
Since $\mathbf g^TQ^{-1}\mathbf g\leq
|\mathbf g|^2/q_{\min}$ and
$|\mathbf g|^2\leq2F_{\rm sep}$ by
Eq.~\eqref{eq:circle} with the original normalization,
the Bell-input estimate gives the second inequality.

Suppose that $\kappa_E\to\infty$ along a sequence
with $G_N/\kappa_E\geq c_0>0$ for all sufficiently
large $\kappa_E$. Equation~\eqref{eq:single_detector}
and the Bell-input estimate give
\begin{equation}
\sqrt{c_0}\leq
\sqrt{\frac{12}{1+\ln\kappa_E}}
+2\sqrt{\frac{\mathbf g^TQ^{-1}\mathbf g}
{\kappa_EF_{\rm sep}}}.
\label{eq:end_geometry_condition}
\end{equation}
Equation~\eqref{eq:comparison} with $\kappa=\kappa_E$
and $\mathcal F_N^{\rm ad}\leq N^2$ gives
$G_N=O(N+\kappa_E/\ln\kappa_E)$.
Both conditions are therefore necessary.

Expanding $\mathbf g^TQ^{-1}\mathbf g$ in the eigenbasis
of $Q$ and using $|\mathbf g|^2\leq2F_{\rm sep}$ and
$Q\succeq(1-r_{\kappa_E}^2)\id_3$ shows that
$\liminf\mathbf g^TQ^{-1}\mathbf g/
(\kappa_EF_{\rm sep})>0$ requires an eigenvector
$\mathbf e$ satisfying
$\mathbf e^TQ\mathbf e=O(\kappa_E^{-1})$ and
$|\mathbf e\cdot\mathbf g|^2\geq cF_{\rm sep}$
for a fixed $c>0$. Conversely, any such unit vector
satisfies
$\mathbf g^TQ^{-1}\mathbf g\geq
|\mathbf e\cdot\mathbf g|^2/(\mathbf e^TQ\mathbf e)$
by the Cauchy--Schwarz inequality.
The geometric interpretation follows from
\begin{equation}
\mathbf e^TQ\mathbf e=
\sum_jw_j\left[
1-|\mathbf t_j|^2+(\mathbf e\cdot\mathbf t_j)^2
\right].
\end{equation}
Reference~\cite{SM} proves that these conditions are also sufficient.

\textit{Binary detectors}---We prove
Eq.~\eqref{eq:binary_law}. Work in an eigenbasis of $E$,
with phases that make $D$ real. For $\mu\in\mathbb R$,
set $T=D+\mu J$, where
$J=\left(\begin{smallmatrix}0&-1\\1&0\end{smallmatrix}\right)$,
and $B_\pm=\pm V_\pm^{-1}T/2$. Since
$V_\pm^\dagger B_\pm+B_\pm^\dagger V_\pm=\pm D$ and
$V^\dagger B=0$, the column $B$ represents the detector
derivatives. With $E_+^{-1}+E_-^{-1}=A^{-1}$, the
orthogonality argument of step (ii) gives
$F_N^{\rm opt}/N\leq\lambda(\mu)\equiv
\lambda_{\max}(T^TA^{-1}T)$.
The convex function $\lambda(\mu)$ diverges as
$|\mu|\to\infty$ and has a minimizer $\mu_*$. Its one-sided
derivatives at $\mu_*$ bracket zero and equal the extrema
of $2(Jv)^TA^{-1}Tv$ over real unit vectors $v$ in the top
eigenspace; therefore, this form vanishes for some such $v$.
Since $Jv\perp v$ in two dimensions, $A^{-1}Tv=\gamma v$
with $\gamma$ real, and
$\lambda(\mu_*)=\gamma^2v^TAv=(v^TDv)^2/(v^TAv)$, which
proves the first bound.

Let $q$ be the weight of $\psi$ on the eigenvector of
$e_2$, and set $\nu_i=\sqrt{e_i(1-e_i)}$ and
$e_i=\sin^2\chi_i$ with $0<\chi_i<\pi/2$. Then
$\mathrm{Var}_\psi E=q(1-q)(e_2-e_1)^2$ and
$\langle A\rangle_\psi-q(1-q)(\nu_1+\nu_2)^2
=[(1-q)\nu_1-q\nu_2]^2$, so
\begin{equation*}
\begin{aligned}
\frac{\langle E\rangle_\psi(1-\langle E\rangle_\psi)}
{\langle A\rangle_\psi}
&\leq1+\frac{(e_2-e_1)^2}{(\nu_1+\nu_2)^2}\\
&=\frac{1}{\cos^2(\chi_2-\chi_1)}=\frac{1}{\mathcal B_E^2}.
\end{aligned}
\end{equation*}
The second bound follows from
$F_C(\psi)=\langle D\rangle_\psi^2/[\langle E\rangle_\psi
(1-\langle E\rangle_\psi)]\leq F_{\rm sep}$. For either
pair $(a,b)=(e_1,e_2)$ or $(1-e_2,1-e_1)$, the contrast
constraint $1\leq b/a\leq\kappa_E$ gives
$\sqrt{ab}\geq\sqrt{\kappa_E}(a+b)/(1+\kappa_E)$. Summing
gives $\mathcal B_E\geq2\sqrt{\kappa_E}/(1+\kappa_E)$ and
the third bound. If $[E,D]=0$, the Cauchy--Schwarz
inequality bounds the first expression by
$\max_iD_{ii}^2/\nu_i^2$, attained by an eigenstate with
$F_C=D_{ii}^2/\nu_i^2\leq F_{\rm sep}$.

For attainability, write a maximizing probe as
$\psi=\sqrt{1-q}\,|e_1\rangle+e^{i\beta}\sqrt q\,|e_2\rangle$.
For $0<q<1$, prepare
$|\Psi_N\rangle=|I_N|^{-1/2}\sum_{k\in I_N}e^{ik\beta}
|N,k\rangle$, where $|N,k\rangle$ is the symmetric Dicke
state with $k$ probes in $|e_2\rangle$ and
$I_N=\{k:|k-Nq|\leq N^{1/4}\}$. Since $k/N\to q$
uniformly on $I_N$ and
\begin{equation*}
\begin{aligned}
\langle e_2|\rho_1|e_1\rangle
&=\frac{e^{i\beta}}{|I_N|}\sum_{k,k+1\in I_N}
\frac{\sqrt{(k+1)(N-k)}}{N}\\
&\to e^{i\beta}\sqrt{q(1-q)},
\end{aligned}
\end{equation*}
the one-probe marginal $\rho_1$ tends to
$|\psi\rangle\langle\psi|$. Measure all probes in
parallel and record the number $N_+$ of positive outcomes.
Then $\partial_\theta\mathbb EN_+=N\tr(\rho_1D)$. At
$\theta_0$ the effects are diagonal, so, given $k$, $N_+$
is the sum of independent binomial counts with parameters
$(N-k,e_1)$ and $(k,e_2)$. Hence
$\mathrm{Var}\,N_+=N\tr(\rho_1A)+(e_2-e_1)^2\,
\mathrm{Var}\,k$, with $\mathrm{Var}\,k\leq N^{1/2}$, and
$F_C\geq(\partial_\theta\mathbb EN_+)^2/\mathrm{Var}\,N_+$
gives $F_N^{\rm opt}/N\to\langle D\rangle_\psi^2/
\langle A\rangle_\psi$. Product probes suffice for
$q\in\{0,1\}$.

For the detector of Example~6 in Supplemental
Material~IX of Ref.~\cite{Das2026} at $k=1$ and $p=1/4$,
$E_\pm=[\id\pm(X-Z)/2]/2$ and $D_\pm=\pm(X+Z)$, so
$A=\id/8$, $D^2=2\id$, and the first expression in
Eq.~\eqref{eq:binary_law} equals $16$. A pure probe with
Bloch vector $\mathbf u$ gives
$F_C(\mathbf u)=4(u_x+u_z)^2/[1-(u_x-u_z)^2/4]\leq8
=F_{\rm sep}$, and $\kappa_E=3+2\sqrt2$, so the asymptotic
enhancement equals $(\kappa_E+1)^2/(4\kappa_E)=2$. The
spectral DQFI for $N$ copies is $4N(N+1)$ by
Eqs.~(SM.IX.17) and (SM.IX.18) of Ref.~\cite{Das2026},
and it exceeds $16N$ for $N\geq4$.

\clearpage
\onecolumngrid

%=========================================================
% Supplemental Material numbering
%=========================================================

\setcounter{section}{0}
\setcounter{subsection}{0}
\setcounter{subsubsection}{0}
\setcounter{equation}{0}
\setcounter{figure}{0}
\setcounter{table}{0}
\setcounter{secnumdepth}{2}

\renewcommand{\thesection}{S\arabic{section}}
\renewcommand{\thesubsection}{\thesection.\Alph{subsection}}
\renewcommand{\thesubsubsection}{\thesubsection.\arabic{subsubsection}}
\makeatletter\renewcommand{\p@subsection}{}\renewcommand{\p@subsubsection}{}\makeatother

\renewcommand{\theequation}{S\arabic{equation}}
\renewcommand{\thefigure}{S\arabic{figure}}
\renewcommand{\thetable}{S\arabic{table}}

\renewcommand{\theHequation}{SM.\arabic{equation}}
\renewcommand{\theHsection}{SM.\arabic{section}}
\renewcommand{\theHsubsection}{SM.\arabic{section}.\arabic{subsection}}
\renewcommand{\theHsubsubsection}{SM.\arabic{section}.\arabic{subsection}.\arabic{subsubsection}}
\renewcommand{\theHfigure}{SM.\arabic{figure}}
\renewcommand{\theHtable}{SM.\arabic{table}}

%=========================================================
% Mathematical notation
%=========================================================

\providecommand{\Tr}{\operatorname{Tr}}
\providecommand{\supp}{\operatorname{supp}}
\providecommand{\diag}{\operatorname{diag}}
\providecommand{\GM}{\operatorname{GM}}
\providecommand{\id}{\mathds{1}}
\providecommand{\ket}[1]{|#1\rangle}
\providecommand{\bra}[1]{\langle#1|}
\providecommand{\hs}[1]{|#1\rangle\!\rangle}
\providecommand{\Fsep}{F_{\mathrm{sep}}}
\providecommand{\Fmem}{F_{\mathrm{mem}}}
\providecommand{\Bhat}{\widehat{\mathcal B}}
\providecommand{\bsigma}{\boldsymbol{\sigma}}

%=========================================================
% Supplemental Material title and authors
%=========================================================

\begin{center}

{\large\bfseries
Supplemental Material for\\[3pt]
``Universal Dephasing Crossover in Qubit Detector Calibration''\par}

\vspace{0.8em}

Tariq Aziz,$^{1,2}$
Augusto Smerzi,$^{3}$
and Dong Wang$^{1}$

\vspace{0.4em}

{\small\itshape
$^{1}$State Key Laboratory of Opto-Electronic Information
Acquisition and Protection Technology, School of Physics,
Anhui University, Hefei 230601, People's Republic of China\\
$^{2}$Department of Physics, Mirpur University of Science and Technology (MUST), Mirpur 10250, AJK, Pakistan\\
$^{3}$College of Engineering Physics,
Shenzhen Technology University,
Shenzhen 518118, China
\par}

\end{center}

\vspace{0.6em}

%=========================================================
% Introduction
%=========================================================

This Supplemental Material establishes the Bell-input
estimate and the analytical bounds required for the
universal comparison theorem. It provides the binary
and polygonal detector constructions, the exact
adaptive--parallel separation certificate, and the
finite-dimensional optimization methods used for
phase estimation under independent dephasing.
The effects of memory noise and the optimal
interrogation length of the single-memory-qubit
protocol are also derived.

The notation follows that of the Letter.
All Fisher information quantities are evaluated locally
at the operating point. Input states, control operations,
and measurement operators are parameter-independent,
although they may depend on the nominal parameter value. The detector output is
classical, neither its postmeasurement probe nor its
environment is accessible, and arbitrary retained
quantum systems are allowed.
The analytical proofs are given in Secs.~S2--S8.
Section~S9 reports the numerical evaluation of the
finite-use phase-estimation quantities.

\vspace{0.5em}

%=========================================================
% Contents
%=========================================================

\section*{Contents}

\begingroup
\small
\setlength{\parskip}{0.15em}

\newcommand{\SMcontents}[2]{%
  \noindent\hyperref[#1]{#2}%
  \nobreak\dotfill\pageref{#1}\par}

\newcommand{\SMsubcontents}[2]{%
  \noindent\hspace*{1.5em}%
  \hyperref[#1]{#2}%
  \nobreak\dotfill\pageref{#1}\par}

\SMcontents{sec:SM1}{S1. Setting and notation}
\SMsubcontents{sec:SM1A}{A. Detector model}
\SMsubcontents{sec:SM1B}{B. Repeated-use strategies}
\SMsubcontents{sec:SM1C}{C. Notation used in the comparison}

\smallskip

\SMcontents{sec:SM2}{S2. Bell-input estimate for the universal comparison}
\SMsubcontents{sec:SM2A}{A. Maximally entangled probe--memory input}

\smallskip

\SMcontents{sec:SM3}{S3. Phase estimation under independent dephasing}
\SMsubcontents{sec:SM3A}{A. Finite-use phase-estimation quantities}
\SMsubcontents{sec:SM3B}{B. Existence and continuity of the limiting function}
\SMsubcontents{sec:SM3C}{C. Bound from the Gaussian random-phase representation}
\SMsubcontents{sec:SM3D}{D. Large-$y$ asymptotics}

\smallskip

\SMcontents{sec:SM4}{S4. Proof of the universal comparison theorem}
\SMsubcontents{sec:SM4A}{A. A probe distribution common to all outcomes}
\SMsubcontents{sec:SM4B}{B. Spectral decomposition of the rotation vector}
\SMsubcontents{sec:SM4C}{C. Isometric representation of detector derivatives}
\SMsubcontents{sec:SM4D}{D. Realizing the residual derivative with a detector family}
\SMsubcontents{sec:SM4E}{E. Orthogonality of derivative terms at different channel uses}
\SMsubcontents{sec:SM4F}{F. Simulation by dephasing followed by a fixed POVM}
\SMsubcontents{sec:SM4G}{G. An explicit uniform error bound}
\SMsubcontents{sec:SM4H}{H. Joint limit and uniform convergence}

\smallskip

\SMcontents{sec:SM5}{S5. Binary and polygonal detector constructions}
\SMsubcontents{sec:SM5A}{A. Binary detector and sequential simulation of dephasing}
\SMsubcontents{sec:SM5B}{B. Regular polygonal detectors}
\SMsubcontents{sec:SM5C}{C. Lower bound using a single retained memory qubit}
\SMsubcontents{sec:SM5D}{D. Attaining enhancement proportional to the contrast}

\smallskip

\SMcontents{sec:SM6}{S6. Asymptotic precision regimes}

\smallskip

\SMcontents{sec:SM7}{S7. Adaptive and parallel phase estimation}
\SMsubcontents{sec:SM7A}{A. An interval in which the parallel GHZ probe is optimal}
\SMsubcontents{sec:SM7B}{B. An explicit four-use adaptive protocol}
\SMsubcontents{sec:SM7C}{C. Gram-matrix semidefinite formulation}
\SMsubcontents{sec:SM7D}{D. Parallel optimization by total-spin decomposition}

\smallskip

\SMcontents{sec:SM8}{S8. Memory noise and implementation requirements}
\SMsubcontents{sec:SM8A}{A. Optimal interrogation length}

\smallskip

\SMcontents{sec:SM9}{S9. Numerical methods and results}
\SMsubcontents{sec:SM9A}{A. Finite-use phase-estimation calculations}
\SMsubcontents{sec:SM9B}{B. Data for the crossover curves}
\SMsubcontents{sec:SM9C}{C. Scope of the numerical calculations}

\endgroup

%=========================================================
% End of Supplemental Material Contents
%=========================================================

%=========================================================
% S1. SETTING AND NOTATION
%=========================================================

\section{Setting and notation}
\label{sec:SM1}

\subsection{Detector model}
\label{sec:SM1A}

A differentiable qubit detector has effects
$E_j(\theta)\succ0$ satisfying
$\sum_jE_j(\theta)=\id$. At the operating point
$\theta_0$, write
\begin{equation}
E_j=w_j(\id+\mathbf t_j\cdot\bsigma),
\qquad
D_j=w_j(a_j\id+\mathbf b_j\cdot\bsigma),
\label{eq:SM_bloch}
\end{equation}
where $D_j=\partial_\theta E_j|_{\theta_0}$,
$w_j>0$, $|\mathbf t_j|<1$,
$a_j\in\mathbb R$, and $\mathbf b_j\in\mathbb R^3$.

Completeness and its derivative give
\begin{equation}
\sum_jw_j=1,\qquad
\sum_jw_j\mathbf t_j=0,\qquad
\sum_jw_ja_j=0,\qquad
\sum_jw_j\mathbf b_j=0.
\label{eq:SM_completeness}
\end{equation}

The eigenvalues of $E_j$ are
$w_j(1\pm|\mathbf t_j|)$. Its condition number is
\begin{equation}
\kappa_j=
\frac{1+|\mathbf t_j|}{1-|\mathbf t_j|}.
\end{equation}
The detector contrast is $\kappa_E=\max_j\kappa_j$. The constraint
$\kappa_E\leq\kappa$ is equivalent to
$|\mathbf t_j|\leq r_\kappa$, where
\begin{equation}
r_\kappa=\frac{\kappa-1}{\kappa+1}.
\end{equation}

For a pure probe with Bloch vector $\mathbf u$,
the classical Fisher information is
\begin{equation}
F_C(\mathbf u)=
\sum_{j=1}^{m}w_j
\frac{(a_j+\mathbf b_j\cdot\mathbf u)^2}
{1+\mathbf t_j\cdot\mathbf u}.
\end{equation}
Its maximum over pure probe states is
\begin{equation}
F_{\rm sep}=\max_{|\mathbf u|=1}F_C(\mathbf u).
\label{eq:SM_Fsep}
\end{equation}

\subsection{Repeated-use strategies}
\label{sec:SM1B}

An $N$-use strategy may employ an arbitrary initial state
of the probe registers and retained quantum memories.
At each detector application, a fresh probe interacts
with the detector, producing a classical outcome $j$.
Parameter-independent quantum controls may act on the
retained systems between applications and may depend
on previous classical outcomes.

The detector output is classical, and neither its
postmeasurement probe nor its environment is accessible. The retained systems may remain
entangled with external reference systems throughout
the protocol. At the end, an arbitrary joint POVM on all retained
systems may depend on the recorded detector outcomes.

Parallel strategies permit arbitrary joint input
states across all detector applications, without
intermediate controls. Adaptive strategies permit
parameter-independent quantum controls between
successive applications, including controls
conditioned on previous detector outcomes.
Both classes allow arbitrary ancillas.

For a separable-probe strategy retaining only classical
information between uses, conditional on previous
classical outcomes, each new
probe contributes at most $F_{\rm sep}$. The chain
rule for classical Fisher information therefore bounds
its total information by $NF_{\rm sep}$. Repeating
an optimal pure probe attains this value.

\subsection{Notation used in the comparison}
\label{sec:SM1C}

The following quantities are used throughout the
repeated-use comparison.

\begin{table}[t]
\centering
\caption{Notation used in the repeated-use comparison.}
\label{tab:SM_notation}
\small
\setlength{\tabcolsep}{4pt}
\renewcommand{\arraystretch}{1.08}
\begin{tabular}{@{}l@{\hspace{1em}}l@{}}
\hline\hline
\textbf{Symbol} & \textbf{Meaning}\\
\hline
$N$ & Number of detector applications\\
$n$ & Number of dephasing-channel applications\\
$\kappa$ & Upper bound on the detector contrast\\
$r_\kappa$ & $(\kappa-1)/(\kappa+1)$\\
$x$ & Ratio of detector applications to contrast, $N/\kappa$\\
$y$ & Total dephasing exponent\\
$f_n^S(y)$ & $n$-use phase QFI normalized by $n^2$\\
$f^S(y)$ & Limiting normalized phase QFI\\
$S$ & Strategy label: parallel or adaptive\\
$\mathbf g$ & Vector defined by
$\sum_jw_j\mathbf t_j\times\mathbf b_j$\\
$Q$ & Positive matrix defined in Eq.~\eqref{eq:SM_gQ}\\
$q_{\min}$ & Smallest eigenvalue of $Q$\\
$d_\kappa$ & Spectral threshold, $(1+\ln\kappa)/\kappa$\\
$\boldsymbol\omega$ & Projection of $\mathbf g$ onto the
spectral subspace of $Q$ with eigenvalues at most $d_\kappa$\\
$\mathbf v$ & Vector satisfying
$Q\mathbf v=(\id_3-\mathsf P_\kappa)\mathbf g$\\
\hline\hline
\end{tabular}
\end{table}

In $f_n^S$, the superscript $S$ labels the strategy
class, while the subscript of the generator $G_S$
in Sec.~\ref{sec:SM7A} denotes the system.
The symbols $\mathsf P_\kappa$, $W_j$, $R_j$, and
$C_j$ are introduced in the proof of the comparison
theorem. The four-dimensional witness $\mathsf L_{\rm w}$ of Sec.~\ref{sec:SM7B} and the six-dimensional observable $L$ of the End Matter are distinct from the detector SLDs $L_j$.

%=========================================================
% S2. BELL-INPUT ESTIMATE
%=========================================================

\section{Bell-input estimate for the universal comparison}
\label{sec:SM2}

\subsection{Maximally entangled probe--memory input}
\label{sec:SM2A}

Let $L_j$ be the symmetric logarithmic derivative
defined by
\begin{equation}
E_jL_j+L_jE_j=2D_j.
\label{eq:SM_Bell_SLD_equation}
\end{equation}

For the maximally entangled probe--memory state
$|\Phi\rangle=(|00\rangle+|11\rangle)/\sqrt2$,
the subnormalized conditional memory states are
$E_j^T/2$, with derivatives $D_j^T/2$.
The QFI of the joint classical--quantum output is
\begin{equation}
F_{\rm Bell}
=\frac12\sum_j\operatorname{Tr}(E_jL_j^2).
\label{eq:SM_FBell}
\end{equation}

We establish the contrast-dependent estimate
\begin{equation}
F_{\rm Bell}
\leq
\frac{C_{\rm Bell}\kappa}{1+\ln\kappa}
F_{\rm sep},
\qquad
C_{\rm Bell}=6.
\label{eq:SM_Bell_bound}
\end{equation}

For each outcome $j$, choose the eigenbasis of $E_j$
and write
\begin{equation}
E_j=b_j
\begin{pmatrix}
k_j^{-1}&0\\
0&1
\end{pmatrix},
\qquad
b_j=\lambda_{\max}(E_j),
\qquad
k_j=\operatorname{cond}(E_j)\leq\kappa,
\label{eq:SM_Bell_E}
\end{equation}
and
\begin{equation}
D_j=
\begin{pmatrix}
\alpha_j&\zeta_j\\
\zeta_j^*&\delta_j
\end{pmatrix}.
\label{eq:SM_Bell_D}
\end{equation}

The SLD equation gives
\begin{equation}
b_j\operatorname{Tr}(E_jL_j^2)
=
k_j\alpha_j^2+\delta_j^2
+\frac{4k_j|\zeta_j|^2}{k_j+1}.
\label{eq:SM_Bell_SLD}
\end{equation}

Let $d\mu$ be normalized Haar measure on pure qubit
states and define
\begin{equation}
f_j(\psi)=
\frac{\langle D_j\rangle_\psi^2}
{\langle E_j\rangle_\psi},
\qquad
H_j=b_j\int f_j(\psi)\,d\mu(\psi).
\label{eq:SM_Bell_H}
\end{equation}

Let $|v_j\rangle$ and $|v_j^\perp\rangle$ be
eigenvectors of $E_j$ with eigenvalues $b_j/k_j$
and $b_j$, respectively. Parameterize a pure state as
\begin{equation}
|\psi\rangle=
\sqrt{1-s}\,|v_j\rangle+
e^{i\varphi}\sqrt{s}\,|v_j^\perp\rangle.
\label{eq:SM_Bell_state}
\end{equation}
Under normalized Haar measure, $s$ and $\varphi$
are independently uniform on $[0,1]$ and
$[0,2\pi)$, respectively. Integration over $\varphi$
gives
\begin{equation}
H_j=
\int_0^1
\frac{
[\alpha_j(1-s)+\delta_js]^2
+2s(1-s)|\zeta_j|^2
}{
(1-s)/k_j+s
}\,ds.
\label{eq:SM_Bell_integral}
\end{equation}

Define
\begin{align}
I_{11}(k)&=
\int_0^1
\frac{(1-s)^2}{(1-s)/k+s}\,ds,
\label{eq:SM_I11}\\
I_{12}(k)&=
\int_0^1
\frac{s(1-s)}{(1-s)/k+s}\,ds,
\label{eq:SM_I12}\\
I_{22}(k)&=
\int_0^1
\frac{s^2}{(1-s)/k+s}\,ds.
\label{eq:SM_I22}
\end{align}

The quadratic form in $\alpha_j,\delta_j$ has matrix
\begin{equation}
\begin{pmatrix}
I_{11}(k_j)&I_{12}(k_j)\\
I_{12}(k_j)&I_{22}(k_j)
\end{pmatrix}.
\end{equation}
Minimizing over $\delta_j$ at fixed $\alpha_j$
therefore gives
\begin{equation}
H_j\geq g(k_j)\alpha_j^2,
\label{eq:SM_g_lower}
\end{equation}
where
\begin{equation}
g(k)=I_{11}(k)-\frac{I_{12}(k)^2}{I_{22}(k)}
=
\frac{k[(k+1)\ln k-2(k-1)]}
{k^2-4k+2\ln k+3},
\label{eq:SM_gk}
\end{equation}
with the continuous extension $g(1)=1/4$.

We first establish the scalar inequality
\begin{equation}
g(k)\geq\frac{1+\ln k}{8},
\qquad k\geq1.
\label{eq:SM_g_log_bound}
\end{equation}
From its variational representation,
\begin{equation}
g(k)=\min_{\delta\in\mathbb R}
\int_0^1
\frac{[(1-s)+\delta s]^2}{(1-s)/k+s}\,ds,
\end{equation}
the function $g(k)$ is nondecreasing in $k$.
For $1\leq k\leq e$, we have
$g(k)\geq g(1)=1/4\geq(1+\ln k)/8$.

For $e\leq k\leq e^3$, Eq.~\eqref{eq:SM_gk}
gives
\begin{equation}
g(e)=\frac{e(3-e)}{e^2-4e+5}>\frac12,
\end{equation}
where the inequality follows from
$3e^2-10e+5<0$. Consequently,
$g(k)\geq g(e)>1/2\geq(1+\ln k)/8$.

For $k\geq e^3$, the denominator in
Eq.~\eqref{eq:SM_gk} is positive and does not
exceed $k^2$. Therefore,
\begin{equation}
g(k)\geq
\ln k-2+\frac{\ln k+2}{k}
\geq\ln k-2
\geq\frac{1+\ln k}{8}.
\end{equation}
These three intervals establish
Eq.~\eqref{eq:SM_g_log_bound} for all $k\geq1$.

Write $H_j=H_j^{\rm d}+H_j^{\rm o}$, where
the diagonal and off-diagonal contributions in
Eq.~\eqref{eq:SM_Bell_integral} are
\begin{align}
H_j^{\rm d}
&=
\int_0^1
\frac{[\alpha_j(1-s)+\delta_js]^2}
{(1-s)/k_j+s}\,ds,\\
H_j^{\rm o}
&=
2|\zeta_j|^2
\int_0^1
\frac{s(1-s)}{(1-s)/k_j+s}\,ds.
\end{align}

The definition of $g(k_j)$ gives
$H_j^{\rm d}\geq g(k_j)\alpha_j^2$.
Since $(1-s)/k_j+s\leq1$,
\begin{equation}
H_j^{\rm d}\geq
\frac{\alpha_j^2+\alpha_j\delta_j+\delta_j^2}{3}
\geq\frac{\delta_j^2}{4},
\qquad
H_j^{\rm o}\geq\frac{|\zeta_j|^2}{3}.
\label{eq:SM_Bell_second_lower}
\end{equation}

Using Eq.~\eqref{eq:SM_Bell_SLD}, we obtain
\begin{equation}
\begin{aligned}
\frac{b_j}{2}\operatorname{Tr}(E_jL_j^2)
&=
\frac{k_j\alpha_j^2+\delta_j^2}{2}
+\frac{2k_j|\zeta_j|^2}{k_j+1}\\
&\leq
\left[\frac{k_j}{2g(k_j)}+2\right]H_j^{\rm d}
+6H_j^{\rm o}\\
&\leq
\left[\frac{4k_j}{1+\ln k_j}+2\right]H_j^{\rm d}
+6H_j^{\rm o}\\
&\leq
\frac{6k_j}{1+\ln k_j}H_j,
\end{aligned}
\label{eq:SM_Bell_outcome}
\end{equation}
where the final inequality uses
$k_j/(1+\ln k_j)\geq1$.

Dividing by $b_j$ gives
\begin{equation}
\frac12\operatorname{Tr}(E_jL_j^2)
\leq
\frac{6k_j}{1+\ln k_j}
\int f_j(\psi)\,d\mu(\psi).
\label{eq:SM_Bell_outcome_final}
\end{equation}

Since $k/(1+\ln k)$ is nondecreasing for $k\geq1$,
summing over outcomes gives
\begin{equation}
\begin{aligned}
F_{\rm Bell}
&\leq
\frac{6\kappa}{1+\ln\kappa}
\sum_j\int f_j(\psi)\,d\mu(\psi)\\
&=
\frac{6\kappa}{1+\ln\kappa}
\int F_C(\psi)\,d\mu(\psi)\\
&\leq
\frac{6\kappa}{1+\ln\kappa}
F_{\rm sep}.
\end{aligned}
\label{eq:SM_Bell_final}
\end{equation}
This establishes Eq.~\eqref{eq:SM_Bell_bound}
with $C_{\rm Bell}=6$ for every full-rank qubit
detector, independently of its number of outcomes.

Retaining $g(k_j)$ in Eq.~\eqref{eq:SM_Bell_outcome}
gives the stronger estimate
\begin{equation}
F_{\rm Bell}\leq\beta(\kappa)F_{\rm sep},
\qquad
\beta(\kappa)=\sup_{1\leq k\leq\kappa}
\max\left\{\frac{k}{2g(k)}+2,6\right\}.
\label{eq:SM_Bell_sharp}
\end{equation}
The function $\beta$ is nondecreasing and satisfies
$\beta(\kappa)\leq6\kappa/(1+\ln\kappa)$.
For $k\geq e^3$, we have $g(k)\geq\ln k-2$,
and $k/(\ln k-2)$ is nondecreasing.
Hence, for $\kappa\geq e^3$,
\begin{equation}
\beta(\kappa)\leq
\max\left\{\beta(e^3),
\frac{\kappa}{2(\ln\kappa-2)}+2\right\}.
\end{equation}
Equation~\eqref{eq:SM_gk} gives
$g(k)=\ln k-2+o(1)$.
Evaluating the supremum at $k=\kappa$ also gives
$\beta(\kappa)\geq\kappa/[2g(\kappa)]+2$.
Combining these bounds establishes
\begin{equation}
\lim_{\kappa\to\infty}
\frac{\beta(\kappa)\ln\kappa}{\kappa}
=\frac12.
\label{eq:SM_Bell_asymptotic}
\end{equation}

%=========================================================
% S3. DEPHASING COMPARISON
%=========================================================

\section{Phase estimation under independent dephasing}
\label{sec:SM3}

\subsection{Finite-use phase-estimation quantities}
\label{sec:SM3A}

Consider the channel
\begin{equation}
\Lambda_{\theta,r}(\rho)
=\Delta_r(U_\theta^\dagger\rho U_\theta),
\qquad
U_\theta=e^{-i\theta Z/2},
\label{eq:SM_channel}
\end{equation}
where
\begin{equation}
\Delta_r(\rho)=
\frac{1+r}{2}\rho+
\frac{1-r}{2}Z\rho Z.
\label{eq:SM_dephasing}
\end{equation}
The dephasing map $\Delta_r$ multiplies the
off-diagonal entries in the $Z$ basis by $r$.

Let $\mathcal F_n^{\rm par}(r)$ and
$\mathcal F_n^{\rm ad}(r)$ denote the optimal quantum
Fisher information for estimating the common phase
$\theta$ applied in each of $n$ channel uses, with
arbitrary ancillas and, respectively, parallel inputs
or sequential adaptive controls.

For the normalized phase-estimation problem, each use
accumulates phase $t/n$, and the QFI is evaluated with
respect to the total phase $t$ at $t=0$. Equivalently,
the normalized QFI is the common-phase QFI divided
by $n^2$.

For $y>0$, define
\begin{equation}
f_n^S(y)=
\frac{\mathcal F_n^S(e^{-y/n})}{n^2},
\qquad
S\in\{\mathrm{par},\mathrm{ad}\},
\label{eq:SM_fn}
\end{equation}
where the superscript $S$ labels the strategy class.

A GHZ input gives
\begin{equation}
f_n^S(y)\geq e^{-2y}.
\label{eq:SM_GHZ_lower}
\end{equation}
Removing dephasing cannot decrease the optimal QFI,
and the noiseless $n$-use QFI is $n^2$. Therefore
\begin{equation}
e^{-2y}\leq f_n^S(y)\leq1.
\label{eq:SM_f_bounds}
\end{equation}
The function $f_n^S(y)$ is nonincreasing in $y$.

\subsection{Existence and continuity of the limiting function}
\label{sec:SM3B}

Fix $0<a\leq b$ and consider an $n$-use protocol
at total dephasing exponent $a$. Starting from $N$
physical channel applications at exponent $b$, group
\begin{equation}
q=\left\lfloor\frac{aN}{bn}\right\rfloor
\label{eq:SM_grouping_q}
\end{equation}
physical applications into each logical application.
The resulting coherence factor is $e^{-bq/N}$,
which is at least $e^{-a/n}$. Additional known
dephasing can therefore reproduce the desired
logical channel. The phase accumulated in each
logical application is $q/N$ times the total physical
phase. Any remaining physical applications are used
on fixed input states and their outputs are discarded.

For sufficiently large $N$, we have $q\geq1$.
For parallel strategies, each logical qubit is encoded
by the isometry $|0\rangle\mapsto|0\rangle^{\otimes q}$,
$|1\rangle\mapsto|1\rangle^{\otimes q}$.
After the $q$ physical channel applications, decoding
gives the logical phase channel with coherence factor
$e^{-bq/N}$ and phase $qt/N$.
For adaptive strategies, the same encoding and
decoding can be applied within each sequential
channel use.

Consequently,
\begin{equation}
f_N^S(b)\geq
\left(\frac{nq}{N}\right)^2f_n^S(a).
\label{eq:SM_grouping_bound}
\end{equation}

For $a=b$, taking $N\to\infty$ gives
\begin{equation}
\liminf_{N\to\infty}f_N^S(a)\geq f_n^S(a)
\end{equation}
for every $n$. The reverse inequality follows
from the definition of the supremum. Hence
\begin{equation}
f^S(y)=
\lim_{n\to\infty}f_n^S(y)
=\sup_{n\geq1}f_n^S(y).
\label{eq:SM_limit_sup}
\end{equation}

For $0<a\leq b$,
\begin{equation}
\left(\frac ab\right)^2f^S(a)
\leq f^S(b)\leq f^S(a).
\label{eq:SM_continuity}
\end{equation}
This proves continuity for $y>0$. Monotonicity
and continuity also imply convergence when the
dephasing exponent depends on $n$ and converges
to a positive finite value.

\subsection{Bound from the Gaussian random-phase representation}
\label{sec:SM3C}

The dephasing channel with coherence factor
$e^{-y/n}$ can be represented as an average over
Gaussian phase rotations with phase variance $2y/n$.
This is an instance of the classical-simulation
method~\cite{DemkowiczDobrzanski2012}.
The mean phase per application is $t/n$. If the
random phases were recorded, their classical Fisher
information for estimating $t$ would be
\begin{equation}
n\frac{(1/n)^2}{2y/n}=\frac1{2y}.
\label{eq:SM_random_phase_FI}
\end{equation}
Conditioned on the recorded phases, the final state of
any parallel or adaptive protocol is obtained by
parameter-independent operations. The actual final
state is obtained by discarding the phase record.
Data processing therefore gives
\begin{equation}
f_n^S(y)\leq\frac1{2y},
\qquad
f^S(y)\leq\frac1{2y},\qquad
S\in\{\mathrm{par},\mathrm{ad}\}.
\label{eq:SM_gaussian}
\end{equation}

For parallel strategies, the finite-use
channel-extension bound~\cite{Kolodynski2013}
gives
\begin{equation}
\mathcal F_n^{\rm par}(r)
\leq
\frac{n^2r^2}{r^2+n(1-r^2)}.
\label{eq:SM_parallel_CE_finite}
\end{equation}
Substituting $r=e^{-y/n}$ and using
$n(e^{2y/n}-1)\geq2y$ yields
\begin{equation}
f_n^{\rm par}(y)\leq\frac1{1+2y}.
\label{eq:SM_parallel_CE}
\end{equation}
It follows that
\begin{equation}
\Phi^{\rm par}(x)
=xf^{\rm par}(2x)
\leq\frac{x}{1+4x}.
\label{eq:SM_parallel_crossover_bound}
\end{equation}

\subsection{\texorpdfstring{Large-$y$ asymptotics}{Large-y asymptotics}}
\label{sec:SM3D}

For fixed $0<r<1$, the optimal asymptotic phase
information under independent dephasing is
\begin{equation}
\lim_{n\to\infty}
\frac{\mathcal F_n^S(r)}{n}
=\frac{r^2}{1-r^2},
\qquad
S\in\{\mathrm{par},\mathrm{ad}\}.
\label{eq:SM_fixed_noise_rate}
\end{equation}
This rate is attainable with spin-squeezed probes~\cite{UlamOrgikh2001,Escher2011,
DemkowiczDobrzanski2012,Kolodynski2013,
Knysh2014,ZhouJiang2021,Kurdzialek2023}.

Fix $a>0$ and set
\begin{equation}
n=\left\lceil\frac ya\right\rceil.
\label{eq:SM_large_y_n}
\end{equation}
Then $e^{-y/n}\geq e^{-a}$ and $y/n\to a$.
Since removing dephasing cannot decrease the optimal
QFI, $\mathcal F_n^S(r)$ is nondecreasing in $r$.
Consequently,
\begin{equation}
\begin{aligned}
yf^S(y)
&\geq
\frac yn
\frac{\mathcal F_n^S(e^{-y/n})}{n}\\
&\geq
\frac yn
\frac{\mathcal F_n^S(e^{-a})}{n}.
\end{aligned}
\label{eq:SM_large_y_lower}
\end{equation}

Taking $y\to\infty$ and using the fixed-noise
asymptotic rate gives
\begin{equation}
\liminf_{y\to\infty}yf^S(y)
\geq\frac{a}{e^{2a}-1}.
\label{eq:SM_large_y_liminf}
\end{equation}
Sending $a\downarrow0$ and using
Eq.~\eqref{eq:SM_gaussian} proves
\begin{equation}
\lim_{y\to\infty}yf^S(y)=\frac12.
\label{eq:SM_large_y}
\end{equation}

%=========================================================
% S4. UNIVERSAL COMPARISON PROOF
%=========================================================

\section{Proof of the universal comparison theorem}
\label{sec:SM4}

We prove the upper bound in Eq.~\eqref{eq:uniform}.
The lower bound follows from the binary detector
construction in Sec.~\ref{sec:SM5}.

\subsection{A probe distribution common to all outcomes}
\label{sec:SM4A}

Rescale all detector derivatives by
$F_{\rm sep}^{-1/2}$. During the proof we set
$F_{\rm sep}=1$.

Define the vector and matrix
\begin{equation}
\mathbf g=\sum_jw_j\mathbf t_j\times\mathbf b_j,
\qquad
Q=\sum_jw_j[
\mathbf t_j\mathbf t_j^T+
(1-|\mathbf t_j|^2)\id_3].
\label{eq:SM_gQ}
\end{equation}
The matrix $Q$ satisfies
\begin{equation}
0\prec Q\preceq\id_3,
\qquad
Q\succeq(1-r_\kappa^2)\id_3.
\label{eq:SM_Q_bounds}
\end{equation}

Fix a unit vector $\mathbf e$ and put
\begin{equation}
s_j=|\mathbf e\times\mathbf t_j|,
\qquad
h_j=\sqrt{1-s_j^2},
\qquad
\mathbf u_j=\frac{\mathbf e\times\mathbf t_j}{s_j}.
\label{eq:SM_circle_variables}
\end{equation}
When $s_j=0$, choose any unit vector perpendicular
to $\mathbf e$.

Average $F_C(\mathbf u)$ over the uniform distribution
of pure probe Bloch vectors $\mathbf u$ on the great
circle perpendicular to $\mathbf e$. For outcome $j$,
choose the angular coordinate such that the projection
of $\mathbf t_j$ onto this plane defines the angular
origin. Terms odd in $\sin\varphi$ vanish by reflection
symmetry. The nonnegative contribution containing
only the constant and $\cos\varphi$ terms in the
probability derivative can be omitted when obtaining
a lower bound on the average Fisher information.
The required angular integral is
\begin{equation}
\frac1{2\pi}\int_0^{2\pi}
\frac{\sin^2\varphi}{1+s_j\cos\varphi}\,d\varphi
=\frac1{1+h_j}.
\label{eq:SM_circle_integral}
\end{equation}
For $s_j=0$, the same identity follows by continuity.
The common probe distribution therefore gives
\begin{equation}
\sum_j
\frac{w_j(\mathbf b_j\cdot\mathbf u_j)^2}
{1+h_j}\leq1.
\label{eq:SM_circle_average}
\end{equation}

Since
$\mathbf e\cdot\mathbf g
=\sum_jw_js_j(\mathbf b_j\cdot\mathbf u_j)$,
Cauchy--Schwarz gives
\begin{equation}
|\mathbf e\cdot\mathbf g|^2
\leq
\sum_jw_js_j^2(1+h_j).
\label{eq:SM_g_cauchy}
\end{equation}
Now
\begin{equation}
\sum_jw_js_j^2=1-\mathbf e^TQ\mathbf e,
\qquad
\sum_jw_jh_j^2=\mathbf e^TQ\mathbf e.
\label{eq:SM_g_sums}
\end{equation}
A second application of Cauchy--Schwarz yields
\begin{equation}
|\mathbf e\cdot\mathbf g|^2
\leq1+\sqrt{\mathbf e^TQ\mathbf e}.
\label{eq:SM_g_geometry}
\end{equation}
Since $Q\preceq\id_3$, this gives $|\mathbf g|^2\leq2$.

\subsection{Spectral decomposition of the rotation vector}
\label{sec:SM4B}

Set
\begin{equation}
d_\kappa=\frac{1+\ln\kappa}{\kappa},
\qquad
\mathsf P_\kappa=
\mathds{1}_{[0,d_\kappa]}(Q).
\label{eq:SM_spectral_projector}
\end{equation}
Decompose
\begin{equation}
\boldsymbol\omega=\mathsf P_\kappa\mathbf g,
\qquad
\mathbf v=Q^{-1}(\id_3-\mathsf P_\kappa)\mathbf g.
\label{eq:SM_omega_v}
\end{equation}
Then
\begin{equation}
\mathbf g=\boldsymbol\omega+Q\mathbf v.
\label{eq:SM_g_decomposition}
\end{equation}

If $\boldsymbol\omega\ne0$, take
$\mathbf e=\boldsymbol\omega/|\boldsymbol\omega|$.
Since $\mathbf e$ belongs to the spectral subspace
of $Q$ with eigenvalues at most $d_\kappa$,
we have $\mathbf e^TQ\mathbf e\leq d_\kappa$ and
$\mathbf e\cdot\mathbf g=|\boldsymbol\omega|$.
Equation~\eqref{eq:SM_g_geometry} then bounds
$|\boldsymbol\omega|^2$.
Every eigenvalue of $Q$ on the complementary
spectral subspace exceeds $d_\kappa$. Using
$|\mathbf g|^2\leq2$ and
$\mathbf v^TQ\mathbf v=
\mathbf g^T(\id_3-\mathsf P_\kappa)Q^{-1}\mathbf g$,
we obtain
\begin{equation}
|\boldsymbol\omega|^2\leq1+\sqrt{d_\kappa},
\qquad
\mathbf v^TQ\mathbf v\leq\frac2{d_\kappa}.
\label{eq:SM_spectral_split}
\end{equation}
The same bounds hold when $\boldsymbol\omega=0$.

\subsection{Isometric representation of detector derivatives}
\label{sec:SM4C}

Let $L_j$ be the symmetric logarithmic derivative
defined by
\begin{equation}
E_jL_j+L_jE_j=2D_j.
\end{equation}
Using the purification representation of quantum
channels~\cite{FujiwaraImai2008,Escher2011,
DemkowiczDobrzanski2012}, set $V_j=E_j^{1/2}$
and define the Stinespring isometry
\begin{equation}
V=\sum_j|j\rangle_{\rm out}|j\rangle_{\rm env}
\otimes V_j.
\label{eq:SM_stinespring}
\end{equation}
POVM normalization gives $V^\dagger V=\id$.
Tracing out the environment register and the
postmeasurement probe gives the classical-output
detector channel. We represent its derivatives
using operator columns
\begin{equation}
W_j=\frac12V_jL_j,
\qquad
R_j=\frac i2V_j(\boldsymbol\omega\cdot\bsigma).
\label{eq:SM_WR_def}
\end{equation}

For a block column $X=(X_j)_j$, define
\begin{equation}
V^\dagger X=\sum_jV_j^\dagger X_j,
\qquad
\|X\|^2=
\left\|\sum_jX_j^\dagger X_j\right\|_\infty.
\label{eq:SM_block_norm}
\end{equation}
A block $X_j$ represents a detector derivative $G_j$
when
\begin{equation}
V_j^\dagger X_j+X_j^\dagger V_j=G_j.
\label{eq:SM_derivative_representation}
\end{equation}

The columns $W_j$ represent the derivatives $D_j$.
The columns $R_j$ represent the common-rotation
derivatives
\begin{equation}
D_j^{\rm rot}
=w_j(\boldsymbol\omega\times\mathbf t_j)
\cdot\bsigma.
\label{eq:SM_Drot}
\end{equation}
The SLD equation and $\sum_jD_j=0$ imply
\begin{equation}
V^\dagger W=\frac i2\mathbf g\cdot\bsigma,
\qquad
V^\dagger R=\frac i2\boldsymbol\omega\cdot\bsigma,
\qquad
\|R\|=\frac{|\boldsymbol\omega|}{2}.
\label{eq:SM_WR}
\end{equation}

For the first norm, note that
\begin{equation}
\sum_jW_j^\dagger W_j
=\frac14\sum_jL_jE_jL_j.
\label{eq:SM_W_sum}
\end{equation}
Its operator norm is no greater than its trace.
The maximally entangled probe gives
\begin{equation}
F_{\rm Bell}=
\frac12\sum_j\operatorname{Tr}(E_jL_j^2).
\label{eq:SM_Bell_recalled}
\end{equation}
The Bell-input estimate in Sec.~\ref{sec:SM2} gives
\begin{equation}
F_{\rm Bell}\leq
\frac{C_{\rm Bell}\kappa}{1+\ln\kappa}
\end{equation}
under the normalization $F_{\rm sep}=1$. Hence
\begin{equation}
\|W\|^2
\leq\frac{C_{\rm Bell}\kappa}
{2(1+\ln\kappa)}.
\label{eq:SM_W_bound}
\end{equation}

Define
\begin{equation}
C_j=\frac i2\left[
(\mathbf t_j\cdot\mathbf v)V_j+
w_j(1-|\mathbf t_j|^2)
E_j^{-1/2}(\mathbf v\cdot\bsigma)
\right].
\label{eq:SM_C}
\end{equation}
Direct multiplication gives
\begin{equation}
V_j^\dagger C_j=
\frac{iw_j}{2}\left[
(\mathbf t_j\cdot\mathbf v)\id+
\bigl(
\mathbf t_j\mathbf t_j^T+
(1-|\mathbf t_j|^2)\id_3
\bigr)\mathbf v\cdot\bsigma
\right].
\label{eq:SM_VC}
\end{equation}
This operator is anti-Hermitian. Summing over $j$,
and using $\sum_jw_j\mathbf t_j=0$, gives
\begin{equation}
V^\dagger C=\frac i2(Q\mathbf v)\cdot\bsigma.
\label{eq:SM_VC_sum}
\end{equation}
Consequently, adding $C$ leaves the represented
effect derivatives unchanged.

The norm inequality
$\|A+B\|^2\leq2(\|A\|^2+\|B\|^2)$ gives
\begin{equation}
\|C_j\|^2
\leq
\frac{w_j(1+|\mathbf t_j|)}2
\left[
(\mathbf t_j\cdot\mathbf v)^2+
(1-|\mathbf t_j|^2)|\mathbf v|^2
\right].
\end{equation}
Summing over $j$ and using
$\|\sum_jC_j^\dagger C_j\|_\infty
\leq\sum_j\|C_j\|^2$ and
$(1+|\mathbf t_j|)/2\leq1$ gives
\begin{equation}
\|C\|^2\leq\mathbf v^TQ\mathbf v.
\label{eq:SM_C_bound}
\end{equation}

Set $B=W-R-C$. Equations
\eqref{eq:SM_spectral_split}--\eqref{eq:SM_C_bound}
give
\begin{equation}
V^\dagger B=0,
\qquad
\|B\|\leq
\sqrt{\frac{C_{\rm Bell}\kappa}
{2(1+\ln\kappa)}}
+\frac{|\boldsymbol\omega|}{2}
+\sqrt{\frac2{d_\kappa}}.
\label{eq:SM_B_bound}
\end{equation}
The first identity follows from
$\mathbf g=\boldsymbol\omega+Q\mathbf v$.

\subsection{Realizing the residual derivative with a detector family}
\label{sec:SM4D}

The condition $V^\dagger B=0$ guarantees that the
residual derivative can be realized by a differentiable
isometry. For real $h$ near zero, define
\begin{equation}
V_h=(V+hB)(\id+h^2B^\dagger B)^{-1/2}.
\label{eq:SM_isometry_family}
\end{equation}
Since $V^\dagger B=0$ and $V^\dagger V=\id$,
\begin{equation}
V_h^\dagger V_h=\id.
\end{equation}
The first derivative of $V_h$ at $h=0$ is $B$.
Writing $V_h=(V_{j,h})_j$, the corresponding detector
effects are $E_j(h)=V_{j,h}^\dagger V_{j,h}$.
Their derivatives at $h=0$ are therefore
$D_j-D_j^{\rm rot}$.

Full rank is preserved for sufficiently small $h$
because every $E_j$ is full rank at $h=0$.

\subsection{Orthogonality of derivative terms at different channel uses}
\label{sec:SM4E}

Purify an arbitrary $N$-use protocol, including its
initial state and all intermediate controls. Use a
fresh inaccessible environment for each detector
application.

The derivative of the final purification for the
residual detector family is a sum of $N$ terms.
Each term has one occurrence of $V$ replaced by $B$.
Consider two terms with $B$ at different detector
applications. Contracting the subsequent isometries
in reverse order gives the factor $V^\dagger B=0$
at the later of these applications. The two derivative
vectors are orthogonal. The argument also holds
for purified controls conditioned on previous
classical detector outcomes.

Each derivative vector has norm at most $\|B\|$.
The pure-state quantum Fisher information is therefore
bounded by
\begin{equation}
F_Q^{\rm residual}\leq4N\|B\|^2.
\label{eq:SM_residual_QFI}
\end{equation}
The same bound applies to the accessible classical
Fisher information after any final measurement.

At the common operating point, the derivative of each
output probability is linear in the detector derivative.
With the local Fisher information summed over outcomes
of positive base probability, its square root is the
Euclidean norm of the probability derivatives divided
by the square roots of those probabilities. Outcomes
of zero base probability have zero first derivative. The triangle inequality and the
preceding bound give
\begin{equation}
\left|
\sqrt{F_N^{\rm opt}(D)}
-\sqrt{F_N^{\rm opt}(D^{\rm rot})}
\right|
\leq2\sqrt N\,\|B\|.
\label{eq:SM_triangle}
\end{equation}
This argument holds for each protocol before taking
the supremum over protocols.

\subsection{Simulation by dephasing followed by a fixed POVM}
\label{sec:SM4F}

Suppose $\boldsymbol\omega\ne0$ and put
$\mathbf e=\boldsymbol\omega/|\boldsymbol\omega|$.
Decompose
\begin{equation}
\mathbf t_j=\mathbf t_j^\parallel+\mathbf t_j^\perp
\label{eq:SM_t_decomposition}
\end{equation}
into components parallel and perpendicular to
$\mathbf e$. Define
\begin{equation}
H_j=w_j\left[
\id+
\left(
\mathbf t_j^\parallel+
\frac{\mathbf t_j^\perp}{r_\kappa}
\right)\cdot\bsigma
\right].
\label{eq:SM_H}
\end{equation}
These operators form a POVM. Their sum is $\id$,
and positivity follows from
\begin{equation}
\left|
\mathbf t_j^\parallel+
\frac{\mathbf t_j^\perp}{r_\kappa}
\right|^2
\leq
\frac{|\mathbf t_j|^2}{r_\kappa^2}
\leq1.
\label{eq:SM_H_positive}
\end{equation}

Dephasing about the axis $\mathbf e$ with coherence
factor $r_\kappa$, followed by the fixed POVM
$\{H_j\}$, reproduces the effects $E_j$.
Inserting the state rotation
$\rho\mapsto U_\tau^\dagger\rho U_\tau$, with
$U_\tau=e^{-i\tau\boldsymbol\omega\cdot\bsigma/2}$,
before the dephasing channel produces the effects
$U_\tau E_jU_\tau^\dagger$, with derivative
$D_j^{\rm rot}$ at $\tau=0$.
Data processing therefore gives
\begin{equation}
F_N^{\rm opt}(D^{\rm rot})
\leq
|\boldsymbol\omega|^2
\mathcal F_N^{\rm ad}(r_\kappa).
\label{eq:SM_rotation_simulation}
\end{equation}
The statement also holds when $\boldsymbol\omega=0$.

Combining Eqs.~\eqref{eq:SM_B_bound},
\eqref{eq:SM_triangle}, and
\eqref{eq:SM_rotation_simulation}, and restoring
the original normalization, gives
\begin{equation}
\begin{aligned}
\sqrt{\frac{F_N^{\rm opt}}{NF_{\rm sep}}}
\leq{}&
|\boldsymbol\omega|
\sqrt{\frac{\mathcal F_N^{\rm ad}(r_\kappa)}N}\\
&+
\sqrt{\frac{2C_{\rm Bell}\kappa}
{1+\ln\kappa}}
+|\boldsymbol\omega|
+2\sqrt{\frac2{d_\kappa}}.
\end{aligned}
\label{eq:SM_finite_comparison}
\end{equation}
Here $\boldsymbol\omega$ is evaluated with the normalized
derivatives. The proof also applies to parallel protocols
when both detector optimizations are restricted to parallel
strategies and $\mathcal F_N^{\rm ad}$ is replaced by
$\mathcal F_N^{\rm par}$.

\subsection{An explicit uniform error bound}
\label{sec:SM4G}

Set
\begin{equation}
L_\kappa=1+\ln\kappa,
\qquad
d_\kappa=\frac{L_\kappa}{\kappa}.
\label{eq:SM_Ld}
\end{equation}
The Bell-input estimate gives
\begin{equation}
F_{\rm Bell}\leq
\frac{C_{\rm Bell}\kappa}{L_\kappa}
F_{\rm sep}.
\end{equation}

The independent Gaussian random-phase representation
of the dephasing channel has phase variance
$-2\ln r_\kappa$ per use. Giving the random phases
to the estimator can only increase the Fisher
information. Hence
\begin{equation}
\mathcal F_N^{\rm ad}(r_\kappa)
\leq
\frac{N}{-2\ln r_\kappa}.
\label{eq:SM_adaptive_gaussian}
\end{equation}
Since
\begin{equation}
-\ln r_\kappa
=2\operatorname{arctanh}(1/\kappa)
\geq\frac2\kappa,
\label{eq:SM_log_r}
\end{equation}
we obtain
\begin{equation}
p\equiv
\frac{\mathcal F_N^{\rm ad}(r_\kappa)}
{N\kappa}
\leq\frac14.
\label{eq:SM_p_bound}
\end{equation}

For any spectral threshold $0<d\leq1$, the argument
of Sec.~\ref{sec:SM4B} gives
$|\boldsymbol\omega|^2\leq1+\sqrt d$ and
$\mathbf v^TQ\mathbf v\leq2/d$.
Write $\omega_d=\sqrt{1+\sqrt d}$.

To improve Eq.~\eqref{eq:SM_C_bound}, use the
Pauli-matrix identity
\begin{equation}
(\mathbf v\cdot\bsigma)(\mathbf t_j\cdot\bsigma)
(\mathbf v\cdot\bsigma)
=
2(\mathbf v\cdot\mathbf t_j)
(\mathbf v\cdot\bsigma)
-|\mathbf v|^2(\mathbf t_j\cdot\bsigma).
\end{equation}
Direct multiplication of Eq.~\eqref{eq:SM_C} gives
\begin{equation}
C_j^\dagger C_j=\frac14c_jE_j,
\qquad
c_j=(\mathbf t_j\cdot\mathbf v)^2+
(1-|\mathbf t_j|^2)|\mathbf v|^2.
\end{equation}
Since $E_j\preceq2w_j\id$ and $c_j\geq0$,
\begin{equation}
\|C\|^2\leq\frac12\sum_jw_jc_j
=\frac12\mathbf v^TQ\mathbf v
\leq\frac1d.
\end{equation}

Using Eq.~\eqref{eq:SM_Bell_sharp} in the derivation
of Eq.~\eqref{eq:SM_finite_comparison}, dividing by
$\sqrt\kappa$, and subtracting $\sqrt p$, we obtain
\begin{equation}
\begin{aligned}
\sqrt{\frac{F_N^{\rm opt}}{N\kappa F_{\rm sep}}}
-\sqrt p
\leq{}&
(\omega_d-1)\sqrt p\\
&+
\frac{\sqrt{2\beta(\kappa)}+\omega_d+2/\sqrt d}
{\sqrt\kappa}.
\end{aligned}
\label{eq:SM_error}
\end{equation}
Since $p\leq1/4$, define
\begin{equation}
\delta_\kappa=
\inf_{0<d\leq1}
\left[
\frac{\omega_d-1}{2}
+
\frac{\sqrt{2\beta(\kappa)}+\omega_d+2/\sqrt d}
{\sqrt\kappa}
\right].
\label{eq:SM_epsilon_definition}
\end{equation}

Taking $d=d_\kappa=L_\kappa/\kappa$, using
$\beta(\kappa)\leq6\kappa/L_\kappa$,
$\omega_d\leq\sqrt2$, and
$(\omega_d-1)/2\leq\sqrt d/4$, gives
\begin{equation}
\delta_\kappa
\leq
\frac{\sqrt{12}+2+\sqrt2+1/(2\sqrt e)}
{\sqrt{L_\kappa}}
<
\frac{7.2}{\sqrt{L_\kappa}},
\label{eq:SM_epsilon}
\end{equation}
where we used $L_\kappa\leq\kappa$ and
$L_\kappa/(4\sqrt\kappa)\leq1/(2\sqrt e)$.

For the asymptotic estimate, take
$d=\min\{1,L_\kappa^2/\kappa\}$.
As $\kappa\to\infty$, the terms containing
$\omega_d-1$, $\omega_d/\sqrt\kappa$, and
$1/\sqrt{d\kappa}$ are all
$o(1/\sqrt{\ln\kappa})$.
Since $\delta_\kappa\geq\sqrt{2\beta(\kappa)/\kappa}$,
Eq.~\eqref{eq:SM_Bell_asymptotic} gives
\begin{equation}
\lim_{\kappa\to\infty}
\delta_\kappa\sqrt{\ln\kappa}=1.
\label{eq:SM_epsilon_asymptotic}
\end{equation}

Taking the supremum over detectors and using the
binary construction for the lower bound gives
\begin{equation}
0\leq
\sqrt{\frac{\mathcal A_N(\kappa)}{\kappa}}
-
\sqrt{\frac{\mathcal F_N^{\rm ad}(r_\kappa)}
{N\kappa}}
\leq\delta_\kappa.
\label{eq:SM_uniform_constant}
\end{equation}
The corresponding additive bound is
$\mathcal A_N(\kappa)/\kappa-p
\leq\delta_\kappa(1+\delta_\kappa)$.

At $N=1$,
$\mathcal A_1(\kappa)\sim\kappa/(2\ln\kappa)$
by Ref.~\cite{AzizDetectorCalibration2026}, whereas
$\mathcal F_1^{\rm ad}(r_\kappa)\leq1$.
The square-root difference is therefore asymptotic
to $1/\sqrt{2\ln\kappa}$. Consequently,
\begin{equation}
\begin{aligned}
\frac1{\sqrt2}
&\leq\liminf_{\kappa\to\infty}
\sqrt{\ln\kappa}\,\Delta(\kappa)\\
&\leq\limsup_{\kappa\to\infty}
\sqrt{\ln\kappa}\,\Delta(\kappa)
\leq1,
\end{aligned}
\end{equation}
where $\Delta(\kappa)$ denotes the supremum over
$N\geq1$ of the square-root difference in
Eq.~\eqref{eq:SM_uniform_constant}.
This establishes the optimal uniform logarithmic
rate.

\subsection{Joint limit and uniform convergence}
\label{sec:SM4H}

For $r_\kappa=(\kappa-1)/(\kappa+1)$,
\begin{equation}
-N\ln r_\kappa
=
\frac{2N}{\kappa}
+O\left(\frac{N}{\kappa^3}\right).
\label{eq:SM_log_asymptotic}
\end{equation}
If $N/\kappa\to x>0$, the continuity established
in Sec.~\ref{sec:SM3} gives
\begin{equation}
\frac{\mathcal F_N^{\rm ad}(r_\kappa)}
{N\kappa}
\longrightarrow xf^{\rm ad}(2x).
\label{eq:SM_phase_joint}
\end{equation}
Equation~\eqref{eq:SM_uniform_constant} then proves
\begin{equation}
\lim_{\substack{N,\kappa\to\infty\\N/\kappa\to x}}
\frac{\mathcal A_N(\kappa)}{\kappa}
=xf^{\rm ad}(2x).
\label{eq:SM_joint_limit}
\end{equation}

We now establish the uniform convergence stated
in Eq.~\eqref{eq:uniform_absolute_main}
of the Letter. Consider an arbitrary sequence
$\kappa_k\to\infty$ and $N_k\geq1$.
Pass to a subsequence for which
$N_k/\kappa_k$ converges in $[0,\infty]$.

For a finite positive limit, Eq.~\eqref{eq:SM_joint_limit}
applies. If $N_k/\kappa_k\to0$, the noiseless bound
$\mathcal F_{N_k}^{\rm ad}\leq N_k^2$ and
Eq.~\eqref{eq:SM_uniform_constant} imply that both
normalized quantities tend to zero.

If $N_k/\kappa_k\to\infty$, fix $a>0$ and set
\begin{equation}
n_k=
\left\lceil
\frac{N_k|\ln r_{\kappa_k}|}{a}
\right\rceil,
\qquad
q_k=\left\lfloor\frac{N_k}{n_k}\right\rfloor.
\label{eq:SM_blocking_infinite}
\end{equation}
Group $q_k$ physical uses into each of the $n_k$
logical uses. The logical coherence factor is
\begin{equation}
r_{\kappa_k}^{q_k}\geq e^{-a},
\label{eq:SM_logical_coherence}
\end{equation}
and the phase accumulated per logical use is
$q_k\theta$.

Since $N_k/\kappa_k\to\infty$,
\begin{equation}
n_k\to\infty,
\qquad
\frac{n_k}{N_k}\to0,
\qquad
q_k=\frac{a\kappa_k}{2}[1+o(1)].
\label{eq:SM_blocking_limits}
\end{equation}
The fixed-noise asymptotic rate and monotonicity in
the coherence factor therefore give
\begin{equation}
\liminf_{k\to\infty}
\frac{\mathcal F_{N_k}^{\rm ad}(r_{\kappa_k})}
{N_k\kappa_k}
\geq
\frac{a}{2(e^{2a}-1)}.
\label{eq:SM_infinite_lower}
\end{equation}
Taking $a\downarrow0$ gives a lower limit of $1/4$.
The Gaussian random-phase bound in
Eq.~\eqref{eq:SM_gaussian} gives the matching
upper limit, equal to
$\lim_{x\to\infty}xf^{\rm ad}(2x)=1/4$.

Every sequence has a subsequence with vanishing
absolute error. A contradiction argument therefore
gives
\begin{equation}
\lim_{\kappa\to\infty}
\sup_{N\geq1}
\left|
\frac{\mathcal A_N(\kappa)}{\kappa}
-\Phi\left(\frac N\kappa\right)
\right|=0.
\label{eq:SM_uniform_absolute}
\end{equation}

Let $\mathcal A_N^{\rm par}(\kappa)$ denote the enhancement
optimized over parallel strategies. Section~\ref{sec:SM3}
treats both strategy classes, the binary detector preserves
the parallel class (Sec.~\ref{sec:SM5A}), and
Sec.~\ref{sec:SM4F} applies to parallel protocols. The
arguments of Secs.~\ref{sec:SM4G} and \ref{sec:SM4H}
therefore give
Eqs.~\eqref{eq:SM_uniform_constant},
\eqref{eq:SM_joint_limit}, and
\eqref{eq:SM_uniform_absolute} with
$\mathcal A_N^{\rm par}$, $\mathcal F_N^{\rm par}$, and
$\Phi^{\rm par}(x)=xf^{\rm par}(2x)$ in place of
$\mathcal A_N$, $\mathcal F_N^{\rm ad}$, and $\Phi$,
respectively.

%=========================================================
% S5. ATTAINMENT
%=========================================================

\section{Binary and polygonal detector constructions}
\label{sec:SM5}

\subsection{Binary detector and sequential simulation of dephasing}
\label{sec:SM5A}

Consider
\begin{equation}
E_\pm(\theta)=
\frac12\left[
\id\pm r(\cos\theta\,X+\sin\theta\,Y)
\right].
\label{eq:SM_binary_detector}
\end{equation}
At $\theta_0=0$, for a pure probe with Bloch vector
$\mathbf u$,
\begin{equation}
F_C(\mathbf u)=
\frac{r^2u_y^2}{1-r^2u_x^2}.
\label{eq:SM_binary_FC}
\end{equation}
The maximum is $F_{\rm sep}=r^2$.

The detector can be written as
\begin{equation}
E_\pm(\theta)=
U_\theta\Delta_r(P_\pm)U_\theta^\dagger,
\qquad
P_\pm=\frac{\id\pm X}{2}.
\label{eq:SM_binary_channel}
\end{equation}

A retained memory qubit $M$ is coupled to a fresh
probe qubit $P$, prepared in $|0\rangle_P$, by a
controlled-NOT gate with $M$ as the control and $P$
as the target. The probe is then measured by the
detector. After outcome $-$, apply $Z$ to $M$.

To verify the resulting channel, write the input
memory state as
\begin{equation}
\rho_M=
\begin{pmatrix}
\rho_{00}&\rho_{01}\\
\rho_{10}&\rho_{11}
\end{pmatrix}.
\label{eq:SM_memory_input}
\end{equation}
The detector outcomes each have probability $1/2$,
independent of $\theta$ and $\rho_M$. After the
outcome-dependent correction, the diagonal entries
are unchanged, while the off-diagonal entries become
$r e^{i\theta}\rho_{01}$ and
$r e^{-i\theta}\rho_{10}$. The resulting channel is
\begin{equation}
\rho_M\longmapsto
\Delta_r(U_\theta^\dagger\rho_MU_\theta)
=\Lambda_{\theta,r}(\rho_M).
\label{eq:SM_memory_channel}
\end{equation}
The construction also works when $M$ is entangled
with an arbitrary spectator system.

The reverse simulation measures the channel output
with the fixed projective measurement $\{P_+,P_-\}$.
The two simulations hold within arbitrary adaptive
strategies. Consequently, optimization over these
strategies gives, for every $N$,
\begin{equation}
F_N^{\rm opt}(E_\pm,D_\pm)
=\mathcal F_N^{\rm ad}(r).
\label{eq:SM_binary_equality}
\end{equation}

The simulations also preserve the parallel strategy
class. For the detector-to-channel simulation, each
input qubit is coupled by a controlled-NOT gate
to its own fresh probe. All detector measurements
are performed without intermediate controls.
The known outcome-dependent $Z$ corrections act
on separate retained input qubits and can be
incorporated into the final collective POVM.
For the channel-to-detector simulation, each
channel output is measured with $\{P_+,P_-\}$.
Optimization restricted to parallel strategies
therefore gives the corresponding equality with
$\mathcal F_N^{\rm par}(r)$.

\subsection{Regular polygonal detectors}
\label{sec:SM5B}

Let $\phi_j=2\pi j/m$ and define
\begin{equation}
E_j(\theta)=
\frac1m\left[
\id+r\{
\cos(\phi_j+\theta)X+
\sin(\phi_j+\theta)Y
\}
\right],
\qquad
0\leq j<m.
\label{eq:SM_polygon_detector}
\end{equation}
These effects sum to $\id$ and have detector contrast
$\kappa=(1+r)/(1-r)$.

After detector outcome $j$, apply the known memory
rotation $e^{-i\phi_jZ/2}$. The outcome probability
is $1/m$, independent of the input state and the
parameter. The corrected memory channel is
$\Lambda_{\theta,r}$. This establishes the same
operational equivalence as Eq.~\eqref{eq:SM_binary_equality}
for each fixed $m\geq2$.

For any detector obtained by dephasing followed by
a fixed measurement, the QFI of the dephased probe
bounds the accessible classical Fisher information.
A pure input with transverse Bloch-vector length $u$
has phase QFI $r^2u^2$. Hence
\begin{equation}
F_{\rm sep}\leq r^2.
\label{eq:SM_polygon_upper}
\end{equation}

At $\theta_0=0$, for an equatorial probe with azimuth
$\varphi$, the Fisher information is
\begin{equation}
F_C(\varphi)=
\sum_j\frac{r^2}{m}
\frac{\sin^2(\varphi-\phi_j)}
{1+r\cos(\varphi-\phi_j)}.
\label{eq:SM_polygon_FC}
\end{equation}
Averaging over $\varphi$ gives
\begin{equation}
\frac1{2\pi}\int_0^{2\pi}
F_C(\varphi)\,d\varphi
=1-\sqrt{1-r^2}.
\label{eq:SM_polygon_average}
\end{equation}
Therefore
\begin{equation}
1-\sqrt{1-r^2}
\leq F_{\rm sep}\leq r^2.
\label{eq:SM_planar_Fsep}
\end{equation}
We can also evaluate the separable optimum exactly
for every $m\geq2$.
For a pure probe of transverse Bloch-vector length
$u$, Eq.~\eqref{eq:SM_polygon_FC} holds with $r$
replaced by $ru$. For fixed azimuth, each summand
is nondecreasing in $u$, since
\begin{equation}
\frac{d}{da}\frac{a^2}{1+a\cos\alpha}
=
\frac{a(2+a\cos\alpha)}
{(1+a\cos\alpha)^2}\geq0
\end{equation}
for $0\leq a<1$. Hence an equatorial probe is optimal.

Set $h=\sqrt{1-r^2}$ and $q=r/(1+h)$. For $r=r_\kappa$, $h=2\sqrt\kappa/(\kappa+1)$ and $q=r_{\sqrt\kappa}$.
Using
\begin{equation}
\frac{r^2\sin^2\alpha}{1+r\cos\alpha}
=1-r\cos\alpha-\frac{1-r^2}{1+r\cos\alpha}
\end{equation}
and the convergent Fourier expansion
\begin{equation}
\frac1{1+r\cos\alpha}
=\frac1h\left[
1+2\sum_{\ell=1}^\infty(-q)^\ell\cos(\ell\alpha)
\right],
\end{equation}
the average over the polygon angles eliminates
all harmonics except integer multiples of $m$.
Summing the remaining geometric series gives
\begin{equation}
F_C(\varphi)=
1-h\frac{1-q^{2m}}
{1-2(-q)^m\cos(m\varphi)+q^{2m}}.
\end{equation}
Maximizing over $\varphi$ yields
\begin{equation}
F_{\rm sep}
=1-h\frac{1-q^m}{1+q^m}.
\label{eq:SM_polygon_exact}
\end{equation}
For $m=2$, this reduces to $r^2$.
For fixed $r$, the separable optimum decreases
monotonically with $m$ and converges to $1-h$.

The channel equivalence gives the exact enhancement
within this detector family,
\begin{equation}
\frac{F_N^{\rm opt}}{NF_{\rm sep}}
=
\frac{\mathcal F_N^{\rm ad}(r)}
{N[1-h(1-q^m)/(1+q^m)]}.
\label{eq:SM_polygon_enhancement}
\end{equation}
For every fixed $m\geq2$, the denominator divided
by $N$ tends to one as $r\to1$. Hence regular
polygonal detectors attain the crossover function
$\Phi$. At finite contrast, taking the supremum
over $m$ gives
\begin{equation}
\mathcal A_N(\kappa)
\geq
\frac{\mathcal F_N^{\rm ad}(r_\kappa)}
{N(1-h_\kappa)},
\qquad
h_\kappa=\sqrt{1-r_\kappa^2}.
\end{equation}

\subsection{Lower bound using a single retained memory qubit}
\label{sec:SM5C}

Repeated applications of the sequential simulation
on a single retained memory qubit produce
\begin{equation}
\rho_M^{(N)}(\theta)=
\frac12
\begin{pmatrix}
1&r^Ne^{iN\theta}\\
r^Ne^{-iN\theta}&1
\end{pmatrix}
\label{eq:SM_memory_N_state}
\end{equation}
from the initial memory state
$|+\rangle=(|0\rangle+|1\rangle)/\sqrt2$.
Its quantum Fisher information with respect to
$\theta$ is
$N^2r^{2N}$. Since $F_{\rm sep}=r^2$ for the
binary detector,
\begin{equation}
\mathcal A_N(\kappa)\geq
Nr_\kappa^{2N-2}.
\label{eq:SM_one_memory}
\end{equation}

At $\theta_0=0$, the projective measurement of $Y$
on the final memory state attains the QFI
$N^2r^{2N}$. The correction $Z$ commutes with the
controlled-NOT gate and the phase channel.
Since $ZYZ=-Y$, the accumulated correction is
implemented by exchanging the two final measurement
outcomes whenever the number of negative detector
outcomes is odd. The protocol requires one retained
memory qubit and one fresh probe qubit per use,
without real-time feed-forward.

\subsection{Sufficiency of the individual-detector condition}
\label{sec:SM5D}

Consider a sequence of detectors and use numbers with
$\kappa_E\to\infty$, $F_{\rm sep}>0$, and
$\liminf N/\kappa_E>0$. Suppose that there exist
unit vectors $\mathbf e$ satisfying
\begin{equation}
q_e\equiv\mathbf e^TQ\mathbf e
=O(\kappa_E^{-1}),
\qquad
|\mathbf e\cdot\mathbf g|^2\geq cF_{\rm sep},
\label{eq:SM_individual_condition}
\end{equation}
for a fixed $c>0$, where $\mathbf g$ is evaluated
using the original detector derivatives.

Complete $\mathbf e$ to a right-handed orthonormal
frame $(\mathbf e_1,\mathbf e_2,\mathbf e)$ and choose
the computational bases of the probe and memory such
that their Pauli operators correspond to these axes.
Write $s_j=|\mathbf e\times\mathbf t_j|$ and let
$\phi_j$ be the azimuth of $\mathbf t_j$ about
$\mathbf e$, measured from $\mathbf e_1$.
For $s_j=0$, choose $\phi_j$ arbitrarily.
Define
\begin{equation}
\mathbf u_j=
-\sin\phi_j\,\mathbf e_1+
\cos\phi_j\,\mathbf e_2,
\qquad
b_{j\perp}=\mathbf b_j\cdot\mathbf u_j.
\end{equation}

Apply a controlled-NOT gate from the memory to a
fresh probe initialized in $|0\rangle$, measure the
probe with the detector, and apply the memory rotation
$e^{-i\phi_j\mathbf e\cdot\bsigma/2}$ conditioned on
outcome $j$. After averaging over the detector outcomes,
POVM completeness guarantees that the memory
populations are unchanged. The off-diagonal matrix
element $\rho_{01}$ is multiplied by
\begin{equation}
\xi(\theta)=\sum_j e^{-i\phi_j}
\langle1|E_j(\theta)|0\rangle.
\label{eq:SM_general_coherence}
\end{equation}
At the operating point,
\begin{equation}
\xi_0\equiv \xi(\theta_0)=\sum_jw_js_j.
\end{equation}
Since $q_e=\sum_jw_j(1-s_j^2)$, we have
\begin{equation}
1-\xi_0=\sum_jw_j(1-s_j)\leq q_e.
\label{eq:SM_general_coherence_bound}
\end{equation}
The derivative of Eq.~\eqref{eq:SM_general_coherence}
and the definition of $\mathbf g$ give
\begin{equation}
\begin{aligned}
\operatorname{Im}\xi'(\theta_0)
&=\sum_jw_jb_{j\perp},\\
\mathbf e\cdot\mathbf g
&=\sum_jw_js_jb_{j\perp}.
\end{aligned}
\label{eq:SM_general_rotation}
\end{equation}
Equation~\eqref{eq:SM_circle_average}, with the
original Fisher-information normalization and
$1+h_j\leq2$, gives
$\sum_jw_jb_{j\perp}^2\leq2F_{\rm sep}$.
Using $\sum_jw_j(1-s_j)^2\leq q_e$ and the
Cauchy--Schwarz inequality, we obtain
\begin{equation}
\left|
\operatorname{Im}\xi'(\theta_0)-\mathbf e\cdot\mathbf g
\right|^2
\leq2q_eF_{\rm sep}.
\label{eq:SM_general_rotation_bound}
\end{equation}
Consequently, for $2q_e\leq c$,
\begin{equation}
\frac{|\operatorname{Im}\xi'(\theta_0)|^2}
{F_{\rm sep}}
\geq
\left(\sqrt c-\sqrt{2q_e}\right)^2.
\label{eq:SM_general_phase_bound}
\end{equation}

Initialize the memory in
$(|0\rangle+|1\rangle)/\sqrt2$ and apply the protocol
$L$ times. The final memory coherence is
$\xi(\theta)^L/2$. At $\theta_0$, a projective
measurement of $\mathbf e_2\cdot\bsigma$ gives
classical Fisher information
\begin{equation}
F_L=L^2\xi_0^{2L-2}
|\operatorname{Im}\xi'(\theta_0)|^2.
\label{eq:SM_general_memory_FI}
\end{equation}
Choose $L=\min\{N,\lfloor\kappa_E\rfloor\}$ and
repeat the protocol independently in complete
blocks of length $L$, discarding any remaining
detector applications. Since
$L\lfloor N/L\rfloor/N\geq1/2$, the individual-detector
enhancement $G_N=F_N^{\rm opt}/(NF_{\rm sep})$
satisfies
\begin{equation}
G_N\geq
\frac L2(1-q_e)^{2L-2}
\left(\sqrt c-\sqrt{2q_e}\right)^2,
\label{eq:SM_individual_lower}
\end{equation}
for $q_e<1$ and $2q_e\leq c$.

The assumed conditions imply $L=\Theta(\kappa_E)$,
$q_e=O(\kappa_E^{-1})$, and
$(1-q_e)^{2L-2}=\Omega(1)$. Hence
\begin{equation}
\liminf_{\kappa_E\to\infty}
\frac{G_N}{\kappa_E}>0.
\end{equation}
The End Matter shows that these conditions are
necessary, so they characterize enhancement
proportional to the contrast, as stated in the Letter.

Geometry alone is insufficient. For the binary
detector $E_\pm(\theta)=[\id\pm(r+\theta)Z]/2$,
with $0<r<1$ and $\theta_0=0$, we have
$q_{\min}=1-r^2=O(\kappa_E^{-1})$ and $\mathbf g=0$.
Direct evaluation gives
$4\|W\|^2=F_{\rm sep}=1/(1-r^2)$.
Equation~\eqref{eq:end_single_detector} with $C=0$
then gives $F_N^{\rm opt}\leq NF_{\rm sep}$.
Independent optimal probes attain equality, yielding
$G_N=1$ for every $N$.

%=========================================================
% S6. PRECISION REGIMES
%=========================================================

\section{Asymptotic precision regimes}
\label{sec:SM6}

Independent repetition of single-use protocols and
optimization over detectors give
\begin{equation}
\mathcal A_N(\kappa)\geq\mathcal A_1(\kappa)
\sim\frac{\kappa}{2\ln\kappa},
\label{eq:SM_short_use}
\end{equation}
as $\kappa\to\infty$, using the single-use result
of Ref.~\cite{AzizDetectorCalibration2026}.
For $N\ll\kappa/\ln\kappa$, this provides a lower
bound that exceeds the single-memory-qubit
enhancement in Eq.~\eqref{eq:SM_one_memory}.

Conversely, Eq.~\eqref{eq:SM_finite_comparison} with
$\mathcal F_N^{\rm ad}\leq N^2$ and
$|\boldsymbol\omega|\leq\sqrt2$ gives
\begin{equation}
\sqrt{\mathcal A_N(\kappa)}\leq
\sqrt2\bigl(1+\sqrt N\bigr)
+\bigl(\sqrt{12}+2\sqrt2\bigr)
\sqrt{\frac{\kappa}{1+\ln\kappa}}.
\label{eq:SM_short_upper}
\end{equation}
Combining this with Eq.~\eqref{eq:SM_short_use} gives
$\mathcal A_N(\kappa)=\Theta(\kappa/\ln\kappa)$
for $N=O(\kappa/\ln\kappa)$.

For $\kappa\geq2$ and $N\leq\kappa$, the inequality
$-\ln r_\kappa\leq2\kappa/(\kappa^2-1)$ and
Eq.~\eqref{eq:SM_one_memory} give
$\mathcal A_N(\kappa)\geq e^{-16/3}N$.
Together with Eqs.~\eqref{eq:SM_short_use}
and \eqref{eq:SM_short_upper}, this establishes
$\mathcal A_N(\kappa)=\Theta(\max\{\kappa/\ln\kappa,N\})$
uniformly for $1\leq N\leq\kappa$.

For $N\geq\kappa$, Eq.~\eqref{eq:SM_uniform_absolute}
and $\inf_{x\geq1}\Phi(x)>0$ establish a uniform
lower bound proportional to $\kappa$. The upper bound
of the same order follows from
Eq.~\eqref{eq:SM_uniform_constant} and the Gaussian
bound. Consequently,
\begin{equation}
\mathcal A_N(\kappa)=
\Theta\bigl(\max\{\kappa/\ln\kappa,\min\{N,\kappa\}\}\bigr)
\label{eq:SM_all_N}
\end{equation}
uniformly in $N\geq1$ as $\kappa\to\infty$.

For $\kappa/\ln\kappa\ll N\ll\kappa$,
Eq.~\eqref{eq:SM_one_memory} gives
\begin{equation}
\frac{\mathcal A_N(\kappa)}N
\geq r_\kappa^{2N-2}\longrightarrow1.
\label{eq:SM_intermediate_lower}
\end{equation}

For the matching upper bound, Eq.~\eqref{eq:SM_finite_comparison}
has a residual term of order
$\sqrt{\kappa/(1+\ln\kappa)}$. In the stated regime
this is $o(\sqrt N)$. The noiseless bound
$\mathcal F_N^{\rm ad}\leq N^2$ and
$|\boldsymbol\omega|^2\leq1+\sqrt{d_\kappa}=1+o(1)$
therefore give the matching upper limit. Hence
\begin{equation}
\mathcal A_N(\kappa)\sim N,
\qquad
\frac{\kappa}{\ln\kappa}\ll N\ll\kappa.
\label{eq:SM_intermediate}
\end{equation}

For $N/\kappa\to x>0$,
Eq.~\eqref{eq:SM_joint_limit} gives
\begin{equation}
\mathcal A_N(\kappa)\sim\kappa\Phi(x).
\label{eq:SM_joint_regime}
\end{equation}

For fixed $0<r<1$, the fixed-noise phase-estimation
rate is
\begin{equation}
\lim_{N\to\infty}
\frac{\mathcal F_N^{\rm ad}(r)}N
=\frac{r^2}{1-r^2}.
\label{eq:SM_fixed_r_rate}
\end{equation}
Consequently, for the binary detector,
\begin{equation}
\lim_{N\to\infty}
\frac{\mathcal F_N^{\rm ad}(r_\kappa)}
{Nr_\kappa^2}
=
\frac1{1-r_\kappa^2}
=
\frac{(\kappa+1)^2}{4\kappa}.
\label{eq:SM_binary_regularized}
\end{equation}

Define the regularized enhancement
$\mathcal A_{\rm reg}(\kappa)=
\sup_{N\geq1}\mathcal A_N(\kappa)$.
The uniform comparison establishes
$\mathcal A_{\rm reg}(\kappa)\sim\kappa/4$.
For fixed $m$ and $\kappa$,
Eqs.~\eqref{eq:SM_fixed_r_rate} and
\eqref{eq:SM_polygon_enhancement} give the exact
asymptotic enhancement of a regular polygonal detector,
\begin{equation}
\lim_{N\to\infty}
\frac{F_N^{\rm opt}}{NF_{\rm sep}}
=
\frac{r_\kappa^2}
{h_\kappa^2[1-h_\kappa(1-q_\kappa^m)/(1+q_\kappa^m)]},
\end{equation}
where $q_\kappa=r_\kappa/(1+h_\kappa)$.
Taking $m\to\infty$ gives
\begin{equation}
\mathcal A_{\rm reg}(\kappa)
\geq
\frac{1+h_\kappa}{h_\kappa^2}
=
\frac{(\kappa+1)(\sqrt\kappa+1)^2}{4\kappa}.
\label{eq:SM_regularized}
\end{equation}
By Eq.~\eqref{eq:binary_law}, the regularized
enhancement restricted to binary detectors is
exactly $(\kappa+1)^2/(4\kappa)$.

At $\kappa=99$, corresponding to a $1\%$ symmetric
binary assignment error, the single-memory-qubit
protocol gives an enhancement of $9.48$ at $N=25$.
The binary maximum is approximately $25.25$,
while regular polygonal detectors approach $30.28$
as $m,N\to\infty$. Optimality of this family over
all detectors at finite contrast remains open.

%=========================================================
% S7. ADAPTIVE AND PARALLEL STRATEGIES
%=========================================================

\section{Adaptive and parallel phase estimation}
\label{sec:SM7}

\subsection{An interval in which the parallel GHZ probe is optimal}
\label{sec:SM7A}

Let
\begin{equation}
R=e^{-y}.
\label{eq:SM_R}
\end{equation}
For one dephasing channel, choose environmental
states $|\varepsilon_0\rangle$ and
$|\varepsilon_1\rangle$ such that
\begin{equation}
\langle\varepsilon_0|\varepsilon_1\rangle=r.
\label{eq:SM_environment_overlap}
\end{equation}

For $n$ parallel uses and a binary string
$u\in\{0,1\}^n$, define
\begin{equation}
|\varepsilon_u\rangle
=\bigotimes_{k=1}^n|\varepsilon_{u_k}\rangle.
\label{eq:SM_environment_branch}
\end{equation}
The two extreme environmental states are
\begin{equation}
|\varepsilon_+\rangle
=|\varepsilon_0\rangle^{\otimes n},
\qquad
|\varepsilon_-\rangle
=|\varepsilon_1\rangle^{\otimes n},
\qquad
\langle\varepsilon_+|\varepsilon_-\rangle
=r^n=R.
\label{eq:SM_environment_extremes}
\end{equation}

For a computational-basis string $u$, put
\begin{equation}
z_u=1-\frac{2|u|}{n}.
\label{eq:SM_zu}
\end{equation}
The phase generator on the system is
\begin{equation}
G_S=\frac1{2n}\sum_{k=1}^n Z_k,
\label{eq:SM_GS}
\end{equation}
with eigenvalue $z_u/2$ on $|u\rangle$.

A parameter-dependent unitary on the purifying
environment leaves the reduced output state unchanged~\cite{FujiwaraImai2008,Escher2011}.
Choose the environment unitary
\begin{equation}
U_E(t)=\exp\left(-\frac{itH}{2}\right),
\qquad
H=
|\varepsilon_+\rangle\langle\varepsilon_+|
-
|\varepsilon_-\rangle\langle\varepsilon_-|.
\label{eq:SM_environment_gauge}
\end{equation}
The resulting purification evolves under
$\exp(it\mathcal K)$, with
\begin{equation}
\mathcal K=G_S-\frac H2.
\label{eq:SM_effective_generator}
\end{equation}
Monotonicity of the QFI under partial trace gives
\begin{equation}
F_Q\leq4\operatorname{Var}(\mathcal K)
\leq4\langle\mathcal K^2\rangle.
\label{eq:SM_purification_bound}
\end{equation}

For a branch $|\varepsilon_u\rangle$, the overlaps are
\begin{equation}
|\langle\varepsilon_+|\varepsilon_u\rangle|^2
=R^{1-z_u},
\qquad
|\langle\varepsilon_-|\varepsilon_u\rangle|^2
=R^{1+z_u}.
\label{eq:SM_branch_overlaps}
\end{equation}
Using the real overlap $R$ gives
\begin{equation}
\langle H\rangle_u
=R^{1-z_u}-R^{1+z_u}
=2R\sinh(yz_u),
\label{eq:SM_H_mean}
\end{equation}
and
\begin{equation}
\begin{aligned}
\langle H^2\rangle_u
&=R^{1-z_u}+R^{1+z_u}-2R^2\\
&=2R\cosh(yz_u)-2R^2.
\end{aligned}
\label{eq:SM_H_second}
\end{equation}

Since the system computational-basis branches are
orthogonal and $\mathcal K$ preserves their system
labels, an arbitrary purified parallel input with
branch probabilities $p_u$ gives
\begin{equation}
\begin{aligned}
4\langle\mathcal K^2\rangle
&=\sum_up_u
\langle\varepsilon_u|(z_u\id-H)^2
|\varepsilon_u\rangle\\
&=\sum_up_uG_y(z_u).
\end{aligned}
\label{eq:SM_parallel_branch_average}
\end{equation}
Here $G_y$ is defined below. Since the $p_u$ form
a probability distribution, Eq.~\eqref{eq:SM_purification_bound}
gives
\begin{equation}
f_n^{\rm par}(y)
\leq\max_{-1\leq z\leq1}G_y(z),
\label{eq:SM_parallel_max}
\end{equation}
where
\begin{equation}
G_y(z)=
z^2-4Rz\sinh(yz)
+2R\cosh(yz)-2R^2.
\label{eq:SM_Gy}
\end{equation}

The function is even. For $0<z\leq1$,
\begin{equation}
\frac{G_y'(z)}z
=
2-4Ry\cosh(yz)
+(2y-4)R\frac{\sinh(yz)}z.
\label{eq:SM_Gy_derivative}
\end{equation}
For $0<y<2$, this expression decreases with $z$,
because both $\cosh(yz)$ and $\sinh(yz)/z$ increase
with $z$, while their coefficients are negative.

At $z=1$,
\begin{equation}
G_y'(1)=2R^2-y(1+3R^2).
\label{eq:SM_Gy_endpoint}
\end{equation}
The derivative is nonnegative if and only if
\begin{equation}
y(e^{2y}+3)\leq2.
\label{eq:SM_yc_condition}
\end{equation}
Let $y_c$ be the unique positive solution of
\begin{equation}
y_c(e^{2y_c}+3)=2,
\qquad
y_c\simeq0.38697.
\label{eq:SM_yc}
\end{equation}

For $0<y\leq y_c$, the function $G_y$ is therefore
nondecreasing on $[0,1]$. Its maximum occurs at $z=1$,
where $G_y(1)=e^{-2y}$. A GHZ input attains this value.
Hence
\begin{equation}
f_n^{\rm par}(y)
=f^{\rm par}(y)
=e^{-2y},
\qquad
0<y\leq y_c.
\label{eq:SM_parallel_GHZ_interval}
\end{equation}

The adaptive construction below uses
\begin{equation}
y_*=4\ln(11/10)<y_c,
\qquad
x_*=\frac{y_*}{2}=2\ln(11/10).
\label{eq:SM_xstar}
\end{equation}
At this value, Eq.~\eqref{eq:SM_parallel_GHZ_interval}
gives $f^{\rm par}(y_*)=e^{-2y_*}$.

\subsection{An explicit four-use adaptive protocol}
\label{sec:SM7B}

The exact adaptive construction is given here with
its basis changes and variational QFI calculation.

Let
\begin{equation}
O=\frac1{785}
\begin{pmatrix}
783&-56\\
56&783
\end{pmatrix},
\qquad
O_\ell=O^\ell,
\qquad
\ell=0,1,2,3.
\label{eq:SM_O}
\end{equation}
Since $783^2+56^2=785^2$, $O$ is orthogonal.
Define
\begin{equation}
J_\ell=
\begin{pmatrix}
0&O_\ell^T\\
O_\ell&0
\end{pmatrix}.
\label{eq:SM_J}
\end{equation}
Each $J_\ell$ is a symmetric involution. The unitary
\begin{equation}
U_\ell=
\frac1{\sqrt2}
\begin{pmatrix}
\id_2&\id_2\\
O_\ell&-O_\ell
\end{pmatrix}
\label{eq:SM_U}
\end{equation}
satisfies
\begin{equation}
J_\ell=U_\ell(Z\otimes\id_2)U_\ell^\dagger.
\label{eq:SM_J_diagonalization}
\end{equation}
Known unitary basis changes before and after each
channel application therefore implement dephasing
with dephasing observable $J_\ell$.

For $y_*=4\ln(11/10)$ and $n=4$, the single-use
coherence factor is $r=10/11$. The dephasing map is
\begin{equation}
\mathcal L_\ell(A)=
\frac{21A+J_\ell AJ_\ell}{22}.
\label{eq:SM_L_channel}
\end{equation}

Start with
\begin{equation}
\rho_0=\operatorname{diag}(1,0,0,0),
\qquad
\dot\rho_0=0.
\label{eq:SM_adaptive_initial}
\end{equation}
The state and its derivative with respect to the
total phase $t$ evolve as
\begin{equation}
\begin{aligned}
\rho_{\ell+1}&=\mathcal L_\ell(\rho_\ell),\\
\dot\rho_{\ell+1}
&=\mathcal L_\ell(\dot\rho_\ell)
+\frac i8[J_\ell,\rho_{\ell+1}].
\end{aligned}
\label{eq:SM_adaptive_update}
\end{equation}

After four applications, choose the Hermitian witness
\begin{equation}
\mathsf L_{\rm w}
=i
\begin{pmatrix}
0&-\mathsf Y_0^T\\
\mathsf Y_0&0
\end{pmatrix},
\qquad
\mathsf Y_0=10^{-3}
\begin{pmatrix}
679&86\\
73&9
\end{pmatrix}.
\label{eq:SM_adaptive_witness_matrix}
\end{equation}

For any Hermitian $\mathsf L_{\rm w}$, the SLD
variational formula gives
\begin{equation}
F_Q(\rho_4,\dot\rho_4)
\geq
2\operatorname{Tr}(\dot\rho_4\mathsf L_{\rm w})
-\operatorname{Tr}(\rho_4\mathsf L_{\rm w}^2).
\label{eq:SM_adaptive_variational}
\end{equation}
Evaluating the right-hand side gives
\begin{equation}
\begin{aligned}
f_4^{\rm ad}(y_*)
&\geq
2\operatorname{Tr}(\dot\rho_4\mathsf L_{\rm w})
-\operatorname{Tr}(\rho_4\mathsf L_{\rm w}^2)\\
&=
\frac{
25573415030907124922993293
}{
54816166921061202250000000
}\\
&>e^{-2y_*}+2.3\times10^{-5}.
\end{aligned}
\label{eq:SM_adaptive_witness}
\end{equation}
The calculation uses rational arithmetic throughout.

For the projective measurement defined by
$\mathsf L_{\rm w}$, let $P_\lambda$ be the spectral
projector onto the eigenspace with eigenvalue $\lambda$.
Define
\begin{equation}
p_\lambda=\operatorname{Tr}(\rho_4P_\lambda),
\qquad
\dot p_\lambda=\operatorname{Tr}(\dot\rho_4P_\lambda).
\label{eq:SM_adaptive_probabilities}
\end{equation}
For $p_\lambda>0$, the elementary inequality
\begin{equation}
\frac{\dot p_\lambda^2}{p_\lambda}
\geq
2\lambda\dot p_\lambda-\lambda^2p_\lambda
\label{eq:SM_adaptive_probability_bound}
\end{equation}
follows from
\begin{equation}
\frac{(\dot p_\lambda-\lambda p_\lambda)^2}
{p_\lambda}\geq0.
\label{eq:SM_adaptive_square}
\end{equation}
For $p_\lambda=0$, differentiability and nonnegativity
of the probability imply $\dot p_\lambda=0$ at the
operating point. These outcomes contribute zero
to the variational expression.
Summing over the measurement outcomes gives
\begin{equation}
F_C\geq
2\operatorname{Tr}(\dot\rho_4\mathsf L_{\rm w})
-\operatorname{Tr}(\rho_4\mathsf L_{\rm w}^2).
\label{eq:SM_adaptive_classical}
\end{equation}
The classical Fisher information of this projective
measurement is therefore at least the lower bound
in Eq.~\eqref{eq:SM_adaptive_witness}.

Together with Eq.~\eqref{eq:SM_parallel_GHZ_interval},
this proves
\begin{equation}
f^{\rm ad}(y_*)>
f^{\rm par}(y_*)=e^{-2y_*}.
\label{eq:SM_adaptive_separation}
\end{equation}
Continuity of both limiting functions gives strict
separation on an open interval containing $y_*$.

\subsection{Gram-matrix semidefinite formulation}
\label{sec:SM7C}

General optimization methods for sequential quantum
estimation strategies use the quantum-comb
representation~\cite{Chiribella2008,Liu2023,
Kurdzialek2025}. Here we derive a Gram-matrix
semidefinite program for $f_n^S(y)$ under independent
dephasing. Let $u,v\in\{0,1\}^n$ be binary strings
and define
\begin{align}
z_u&=1-\frac{2|u|}{n},
\label{eq:SM_gram_z}\\
K_{uv}&=r^{d_H(u,v)},
\label{eq:SM_gram_K}\\
T_{uv}&=\frac12(z_u-z_v)K_{uv},
\qquad
r=e^{-y/n},
\label{eq:SM_gram_T}
\end{align}
where $d_H$ denotes Hamming distance.

For adaptive strategies, define Hermitian Gram
matrices recursively, with the most recent
computational-basis index ordered first,
\begin{equation}
G_0=(1),
\qquad
G_k=P_k\oplus(G_{k-1}-P_k),
\qquad
0\preceq P_k\preceq G_{k-1}.
\label{eq:SM_gram_recursion}
\end{equation}
For parallel strategies, $G_n$ is instead any
diagonal probability matrix.

Let $W_0$ be real skew-symmetric and $B_0$ real
symmetric. With the entrywise inner product
$\langle A,B\rangle=\operatorname{Tr}(A^TB)$,
the finite-use optimization is
\begin{equation}
f_n^S(y)=
\sup
\left\{
2\langle T,W_0\rangle-\langle K,B_0\rangle:
\begin{pmatrix}
G_n&W_0\\
W_0^T&B_0
\end{pmatrix}\succeq0
\right\}.
\label{eq:SM_gram_SDP}
\end{equation}
For the adaptive class, the optimization also includes
the recursive variables $P_k$. For the parallel class,
it is over diagonal probability matrices $G_n$.

To establish the recursion, purify all controls.
At each dephasing-channel application, an isometry
splits each predecessor vector into two orthogonal
components corresponding to the two computational-basis
values.
The Gram matrices of these components sum to the
Gram matrix of the predecessor vectors. This gives
Eq.~\eqref{eq:SM_gram_recursion}.
Conversely, every positive-semidefinite split is
implemented by an isometry because it preserves
the pairwise inner products. Extending the isometry
on its unused orthogonal complement supplies a
physical sequential circuit.

For a fixed final Gram matrix, let $M$ have the
branch vectors corresponding to the computational-basis
paths as its columns. Then
\begin{equation}
M^\dagger M=G_n,
\qquad
\rho=MKM^\dagger,
\qquad
\dot\rho=MiTM^\dagger.
\label{eq:SM_gram_state}
\end{equation}

The SLD variational formula is
\begin{equation}
F_Q(\rho,\dot\rho)=
\max_{L=L^\dagger}
\left[
2\operatorname{Tr}(\dot\rho L)
-\operatorname{Tr}(\rho L^2)
\right].
\label{eq:SM_gram_variational}
\end{equation}
Set $Y=M^\dagger LM$ and
$B_0=M^\dagger L^2M$. Positivity of the Gram
matrix of the branch vectors and their images
under $L$ gives
\begin{equation}
\begin{pmatrix}
G_n&Y\\
Y^\dagger&B_0
\end{pmatrix}\succeq0.
\label{eq:SM_gram_positivity}
\end{equation}

Conversely, the generalized Schur complement of
Eq.~\eqref{eq:SM_gram_positivity} gives
$B_0\succeq Y^\dagger G_n^+Y$, together with
$\operatorname{ran}(Y)\subseteq\operatorname{ran}(G_n)$,
where $G_n^+$ is the Moore--Penrose inverse.
Since $Y=Y^\dagger$, the minimum admissible $B_0$
is realized by $L=(M^\dagger)^+YM^+$.

The objective is
$2\operatorname{Tr}(iTY)-\operatorname{Tr}(KB_0)$.
Because $K$ and $T$ are real, simultaneous
complex conjugation of the Gram variables and
the transformation $Y\mapsto-\overline{Y}$
preserve feasibility and the objective.
Averaging the two feasible solutions gives real
symmetric matrices $G_k$, $P_k$, and $B_0$,
and a purely imaginary Hermitian matrix
$Y=iW_0$, where $W_0$ is real and skew-symmetric.
A unitary transformation of the block matrix in
Eq.~\eqref{eq:SM_gram_positivity} then gives
Eq.~\eqref{eq:SM_gram_SDP}.

Let $\Pi_k=X^{\otimes k}$ denote the permutation
that complements every bit of a binary string.
The kernels satisfy
$\Pi_nK\Pi_n=K$ and $\Pi_nT\Pi_n=-T$.
The Gram recursion and the SDP objective are invariant
under simultaneous bit complementation of the Gram
variables and the transformations
$W_0\mapsto-\Pi_nW_0\Pi_n$ and
$B_0\mapsto\Pi_nB_0\Pi_n$.

Averaging over this symmetry permits the restrictions
$\Pi_nG_n\Pi_n=G_n$,
$\Pi_nB_0\Pi_n=B_0$, and
$\Pi_nW_0\Pi_n=-W_0$.
In the even and odd eigenspaces of $\Pi_n$, the
block-positivity constraint therefore separates
into two positive-semidefinite constraints of
dimension $2^n$. We use this reduction in the
adaptive numerical optimization.

\subsection{Parallel optimization by total-spin decomposition}
\label{sec:SM7D}

For parallel strategies, permutation averaging in
Eq.~\eqref{eq:SM_gram_SDP} permits the diagonal
Gram matrix to be chosen invariant under permutations
of the $n$ channel uses. Let $q_h$ denote the total
input probability of computational-basis strings
with Hamming weight $h$, with $q_h\geq0$ and
$\sum_{h=0}^nq_h=1$. The diagonal entries of the
Gram matrix are then
\begin{equation}
(G_n)_{uu}=\frac{q_{|u|}}{\binom{n}{|u|}}.
\label{eq:SM_symmetric_weights}
\end{equation}

Define
\begin{equation}
J_x=\frac12\sum_{k=1}^n X_k,
\qquad
J_z=\frac12\sum_{k=1}^n Z_k,
\qquad
\tanh\beta=r.
\label{eq:SM_Jx}
\end{equation}
The dephasing kernel satisfies
\begin{equation}
K=(\id+rX)^{\otimes n}
=(1-r^2)^{n/2}e^{2\beta J_x}.
\label{eq:SM_spin_identity}
\end{equation}

In the total-spin decomposition, the spin-$j$
representation occurs with multiplicity
\begin{equation}
d_{n,j}=
\binom{n}{n/2-j}
-\binom{n}{n/2-j-1},
\label{eq:SM_spin_multiplicity}
\end{equation}
where a binomial coefficient with a negative lower
index is defined to be zero.

Let $A_j$ be diagonal in the spin-$j$ basis
$\{|j,m_z\rangle\}_{m_z=-j}^{j}$, with
\begin{equation}
(A_j)_{m_zm_z}
=
\sqrt{
\frac{q_{n/2-m_z}}{\binom{n}{n/2-m_z}}
}.
\label{eq:SM_spin_weights}
\end{equation}
The corresponding subnormalized output block and
its total-phase derivative are
\begin{equation}
\begin{aligned}
\rho_j&=
(1-r^2)^{n/2}
A_j e^{2\beta J_x^{(j)}}A_j,\\
\dot\rho_j&=\frac{i}{n}
[J_z^{(j)},\rho_j].
\end{aligned}
\label{eq:SM_spin_output}
\end{equation}

Since the output is block diagonal and the block
probabilities are parameter-independent, its QFI
is the sum of the QFI contributions from the
subnormalized blocks, including their multiplicities.
Consequently,
\begin{equation}
f_n^{\rm par}(y)=
\max_{\substack{q_h\geq0\\\sum_hq_h=1}}
\sum_jd_{n,j}F_Q(\rho_j,\dot\rho_j),
\qquad r=e^{-y/n}.
\label{eq:SM_spin_optimization}
\end{equation}
Here the QFI of each subnormalized block is defined
by the variational expression
Eq.~\eqref{eq:SM_gram_variational}.
Concavity in the weights $q_h$ follows from the
semidefinite formulation in
Eq.~\eqref{eq:SM_gram_SDP}.

The reduction preserves the global parallel optimum
and replaces the optimization over $2^n$ input
probabilities by an optimization over $n+1$ Hamming
weights. The numerical evaluations are reported in
Sec.~\ref{sec:SM9}.

%=========================================================
% S8. MEMORY NOISE
%=========================================================

\section{Memory noise and implementation requirements}
\label{sec:SM8}

Suppose the same parameter-independent memory noise
channel acts independently after each detector application.
Assume that this channel is
covariant under rotations about $Z$ and multiplies
the transverse coherence by $\eta$ per application:
\begin{equation}
\rho_{01}\longmapsto\eta\rho_{01},
\qquad
0\leq\eta\leq1.
\label{eq:SM_memory_coherence}
\end{equation}

Starting from $|+\rangle$, the sequential simulation
produces a memory state with off-diagonal element
$\rho_{01}^{(N)}=(r_\kappa\eta)^N e^{iN\theta}/2$.
The longitudinal Bloch component is independent
of $\theta$, although it may change under the
memory channel. The phase QFI is
\begin{equation}
F_N=N^2(r_\kappa\eta)^{2N}.
\label{eq:SM_memory_noise}
\end{equation}
Relative to the ideal-memory value
$N^2r_\kappa^{2N}$, the exact loss factor is
$\eta^{2N}$. For memory dephasing at rate $\gamma$
over an interval $\Delta t$ per use, this factor is
$e^{-2N\gamma\Delta t}$.

This expression covers memory dephasing, amplitude
damping, and depolarizing noise when $\eta$ is chosen
as the corresponding transverse-coherence factor.

Define the effective contrast of the combined
detector and memory coherence factor by
\begin{equation}
\kappa_{\rm eff}
=
\frac{1+r_\kappa\eta}{1-r_\kappa\eta}.
\label{eq:SM_effective_contrast_exact}
\end{equation}
For memory dephasing at rate $\gamma$ over an interval
$\Delta t$ per use, $\eta=e^{-\gamma\Delta t}$.
At large $\kappa$ and small $\gamma\Delta t$,
\begin{equation}
\kappa_{\rm eff}
\simeq
\frac{\kappa}{1+\kappa\gamma\Delta t/2}.
\label{eq:SM_effective_contrast}
\end{equation}
This effective contrast is a parameter of the combined
coherence factor, not the condition number of the detector
effects. It satisfies $\kappa_{\rm eff}/\kappa\to1$ when
$\kappa\gamma\Delta t\to0$.
Equation~\eqref{eq:SM_memory_noise} also gives
$F_N/F_N^{\rm ideal}\to1$ when
$N\gamma\Delta t\to0$.
For $\kappa\to\infty$ and $N/\kappa\to x>0$, both conditions require
$\gamma\Delta t\ll1/\kappa$.

\subsection{Optimal interrogation length}
\label{sec:SM8A}

Consider independent repetitions of the
single-memory-qubit protocol, with the memory
measured and reinitialized after every $L$ detector
applications. Let $N_{\rm tot}=bL$ denote the total
number of detector applications, where $b$ is the
number of repetitions. Additivity of the Fisher
information for independent repetitions gives
\begin{equation}
F_{N_{\rm tot}}^{(1M)}
=bL^2(r_\kappa\eta)^{2L}
=N_{\rm tot}L(r_\kappa\eta)^{2L}.
\label{eq:SM_repeated_blocks}
\end{equation}
For the rotating binary detector,
$F_{\rm sep}=r_\kappa^2$. The enhancement relative
to the separable-probe benchmark is therefore
\begin{equation}
\mathcal G_L^{(1M)}
=
\frac{L(r_\kappa\eta)^{2L}}{r_\kappa^2}.
\label{eq:SM_block_enhancement}
\end{equation}

For $0<r_\kappa\eta<1$, the ratio of the
enhancements at two successive interrogation lengths is
\begin{equation}
\frac{\mathcal G_{L+1}^{(1M)}}
{\mathcal G_L^{(1M)}}
=
\frac{L+1}{L}(r_\kappa\eta)^2.
\label{eq:SM_block_ratio}
\end{equation}
This ratio decreases monotonically with $L$.
It is at least one precisely when
$L\leq(r_\kappa\eta)^2/[1-(r_\kappa\eta)^2]$.
An optimal integer interrogation length is
therefore
\begin{equation}
L_{\rm opt}=
\max\left\{
1,\left\lceil
\frac{(r_\kappa\eta)^2}
{1-(r_\kappa\eta)^2}
\right\rceil
\right\}.
\label{eq:SM_block_optimum}
\end{equation}
If $(r_\kappa\eta)^2/[1-(r_\kappa\eta)^2]$ is a
positive integer, that integer and the next integer
give the same enhancement. When $\eta=0$, the
Fisher information vanishes for every $L$, and
$L=1$ is an admissible maximizer.

For a binary detector with symmetric assignment
error $\varepsilon$, we have
$r_\kappa=1-2\varepsilon$.
With $\eta=e^{-\gamma\Delta t}$,
\begin{equation}
-2\ln(r_\kappa\eta)
=
4\varepsilon+2\gamma\Delta t+O(\varepsilon^2).
\label{eq:SM_block_dephasing}
\end{equation}
As $\varepsilon,\gamma\Delta t\to0$, the optimal
interrogation length and the corresponding
enhancement satisfy
\begin{equation}
\begin{aligned}
L_{\rm opt}
&\sim\frac1{4\varepsilon+2\gamma\Delta t},\\
\mathcal G_{L_{\rm opt}}^{(1M)}
&\sim\frac1{e(4\varepsilon+2\gamma\Delta t)}.
\end{aligned}
\label{eq:SM_block_asymptotic}
\end{equation}

For $\varepsilon=0.01$ and
$\gamma\Delta t=0.005$,
Eqs.~\eqref{eq:SM_block_enhancement}
and \eqref{eq:SM_block_optimum} give
$L_{\rm opt}=20$ and
$\mathcal G_{L_{\rm opt}}^{(1M)}=7.59909678\ldots$.

These results optimize the interrogation length
within the single-memory-qubit protocol family.
They do not establish optimality over general
adaptive strategies in the presence of memory noise.
The analysis includes detector imperfections through
$r_\kappa$ and memory noise through $\eta$.
Errors in probe preparation, controlled-NOT operations,
memory reset, and final measurement are not included.
The resource count is the number of detector
applications and does not include the time required
for memory preparation, measurement, and reset.

%=========================================================
% S9. NUMERICAL DATA AND REPRODUCIBILITY
%=========================================================

\section{Numerical methods and results}
\label{sec:SM9}

\subsection{Finite-use phase-estimation calculations}
\label{sec:SM9A}

The adaptive finite-use values were verified by
solving the Gram-matrix semidefinite program in
Eq.~\eqref{eq:SM_gram_SDP}, using the bit-flip
symmetry reduction described in Sec.~\ref{sec:SM7C}.
The calculations used MATLAB R2023a (Update 6),
CVX 2.2 (Build 9), and the SeDuMi solver distributed
with CVX, with the CVX precision setting
\texttt{high}. All 45 adaptive crossover values
in Table~\ref{tab:SM_crossover_data} were reproduced
with an absolute discrepancy below $5\times10^{-8}$.

The symmetry-reduced and unreduced adaptive
formulations were compared at every tabulated
crossover point for $n=4,5$ and at $x=0.30,0.45$
for $n=6$. The maximum absolute difference between
their objectives was $1.14\times10^{-9}$.
Independent dual programs were solved for the six
cases in Table~\ref{tab:SM_finite_phase} and the
two cases in Table~\ref{tab:SM_equalN}.
The maximum absolute primal--dual objective
differences were $1.83\times10^{-9}$ and
$6.57\times10^{-11}$ for adaptive and parallel
strategies, respectively. The maximum recorded
primal and dual constraint violations were
$2.79\times10^{-9}$ and $1.08\times10^{-10}$,
respectively.

The verification comprised 51 symmetry-reduced
adaptive SDP runs, including eight benchmark runs
and 43 additional crossover calculations.
Of these 51 runs, 38 returned the solver status
\texttt{Inaccurate/Solved}. The reported objective
differences and constraint violations include
these runs.

The $48$-use parallel values are obtained separately
from the total-spin-sector optimization in
Sec.~\ref{sec:SM7D}. They are not outputs of the
adaptive Gram-matrix SDP.

Agreement between the reduced and unreduced
optimizations, small primal--dual objective
differences, and small constraint violations
provide numerical consistency checks.
The reported residuals are evaluated in
floating-point arithmetic and do not constitute
rigorous bounds on the optimization error.
The adaptive--parallel separations in the End Matter
of the Letter and in Sec.~\ref{sec:SM7} are verified in
exact arithmetic and do not rely on these calculations.

The finite-use phase QFI was also evaluated
independently in the eigenbasis of $\rho$ using
\begin{equation}
F_Q(\rho,\dot\rho)=
2\sum_{\lambda_i+\lambda_j>0}
\frac{|\dot\rho_{ij}|^2}{\lambda_i+\lambda_j}.
\label{eq:SM_spectral_QFI}
\end{equation}
Negative eigenvalues arising from numerical
roundoff were set to zero. Terms with
$\lambda_i+\lambda_j\leq10^{-11}$ were omitted.
The maximum difference between the reconstructed
spectral QFI and the SDP objective was
$8.53\times10^{-10}$.
Varying the denominator cutoff from $10^{-13}$
to $10^{-9}$ changed the QFI by at most
$8.44\times10^{-11}$.

\begin{table}[ht]
\centering
\caption{Normalized phase QFI for $n$ channel uses.
The GHZ values are obtained from $r^{2n}$, and CE
denotes the parallel channel-extension bound
$r^2/[r^2+n(1-r^2)]$. The parallel and adaptive
optima are obtained by numerical optimization.}
\label{tab:SM_finite_phase}
\begin{ruledtabular}
\begin{tabular}{rrrrrr}
$n$ & $r$ & GHZ & Parallel & Adaptive & CE\\
\hline
2 & 0.8 & 0.409600 & 0.411022 & 0.411022 & 0.470588\\
3 & 0.8 & 0.262144 & 0.293611 & 0.301271 & 0.372093\\
4 & 0.8 & 0.167772 & 0.230821 & 0.241780 & 0.307692\\
4 & 0.5 & 0.003906 & 0.065511 & 0.065924 & 0.076923\\
4 & $10/11$ & 0.466507 & 0.466507 & 0.466628 & 0.543478\\
5 & 0.9 & 0.348678 & 0.359531 & 0.368721 & 0.460227
\end{tabular}
\end{ruledtabular}
\end{table}

\subsection{Data for the crossover curves}
\label{sec:SM9B}

Table~\ref{tab:SM_crossover_data} gives the normalized
phase QFI $f_n^S(2x)$ used for the finite-use
crossover curves. The plotted quantities are
$x f_n^S(2x)$.

\begin{table}[ht]
\centering
\caption{Normalized phase QFI $f_n^S(2x)$ for the
finite-use crossover curves. The adaptive values
are obtained by Gram-matrix semidefinite optimization.
The 48-use parallel values are obtained by the
total-spin reduction in Sec.~\ref{sec:SM7D}.}
\label{tab:SM_crossover_data}
\setlength{\tabcolsep}{4pt}
\begin{ruledtabular}
\begin{tabular}{rrrrr}
$x$ & $f_4^{\rm ad}$ & $f_5^{\rm ad}$
& $f_6^{\rm ad}$ & $f_{48}^{\rm par}$\\
\hline
0.050000 & 0.8187308 & 0.8187308 & 0.8187308 & 0.8187308\\
0.100000 & 0.6703200 & 0.6703200 & 0.6703200 & 0.6703200\\
0.150000 & 0.5488116 & 0.5488116 & 0.5488116 & 0.5488116\\
0.175000 & 0.4965853 & 0.4965853 & 0.4965853 & 0.4965853\\
0.190620 & 0.4666281 & 0.4667640 & 0.4668664 & 0.4665074\\
0.212500 & 0.4305337 & 0.4311280 & 0.4314989 & 0.4278664\\
0.250000 & 0.3817344 & 0.3830287 & 0.3838152 & 0.3754579\\
0.300000 & 0.3330006 & 0.3351099 & 0.3363883 & 0.3245941\\
0.375000 & 0.2797634 & 0.2829080 & 0.2848365 & 0.2719178\\
0.450000 & 0.2400356 & 0.2440858 & 0.2466109 & 0.2354170\\
0.550000 & 0.1997228 & 0.2049893 & 0.2083280 & 0.2009092\\
0.700000 & 0.1570092 & 0.1635183 & 0.1677334 & 0.1659841\\
0.850000 & 0.1266885 & 0.1340439 & 0.1388738 & 0.1421909\\
1.000000 & 0.1039691 & 0.1118980 & 0.1171984 & 0.1247802\\
1.200000 & 0.0815259 & 0.0897654 & 0.0954572 & 0.1075930
\end{tabular}
\end{ruledtabular}
\end{table}

\begin{table}[ht]
\centering
\caption{Numerical comparison of adaptive and
parallel phase-estimation strategies for $n=6$
at the same total dephasing exponent $y=2x$.
The relative advantage is
$f_6^{\rm ad}(2x)/f_6^{\rm par}(2x)-1$.}
\label{tab:SM_equalN}
\begin{ruledtabular}
\begin{tabular}{rrrr}
$x$ & $f_6^{\rm ad}$ & $f_6^{\rm par}$
& Relative advantage\\
\hline
0.30 & 0.3363883 & 0.3236632 & $3.93\%$\\
0.45 & 0.2466109 & 0.2317773 & $6.40\%$
\end{tabular}
\end{ruledtabular}
\end{table}

For $n=6$, the relative adaptive advantages are
$3.93\%$ and $6.40\%$ at $x=0.30$ and $x=0.45$,
respectively, as reported in Table~\ref{tab:SM_equalN}.
At the same values of $x$, the six-use adaptive
values exceed the 48-use parallel values by
$3.63\%$ and $4.75\%$, respectively.

The six-use adaptive values are smaller than
the 48-use parallel values at the tabulated
points with $x\geq0.85$. These finite-use comparisons do not establish
whether the limiting adaptive and parallel
crossover functions differ strictly at these points.
By Eq.~\eqref{eq:SM_limit_sup}, the exact
finite-use optima provide lower bounds on
their corresponding limiting functions.
No rigorous estimate of the difference between
the 48-use parallel optimum and the limiting
parallel function is inferred from the numerical
calculations.

The entry $x=0.190620$ in
Table~\ref{tab:SM_crossover_data} denotes
the rounded value of $2\ln(11/10)$.
The calculations at this point use the
unrounded value.

At $x_*=2\ln(11/10)$, the parallel optimum equals
the GHZ value for every $n$ by
Eq.~\eqref{eq:SM_parallel_GHZ_interval}. The adaptive
certificate in Eq.~\eqref{eq:SM_adaptive_witness}
establishes the strict separation analytically;
no numerical difference is used to establish it.

\subsection{Scope of the numerical calculations}
\label{sec:SM9C}

The numerical calculations optimize finite-use
phase estimation under independent dephasing.
They do not involve optimization over detector
geometries. The universal detector comparison
follows from the analytical proof in
Sec.~\ref{sec:SM4}. The strict separation of the
limiting adaptive and parallel functions follows from
the exact certificates in the End Matter of the Letter
and in Sec.~\ref{sec:SM7}. Neither result depends on
the accuracy of a numerical optimization.

\end{document}